\documentclass[pdflatex,sn-mathphys-num]{sn-jnl}

\usepackage{graphicx}%
\usepackage{multirow}%
\usepackage{amsmath,amssymb,amsfonts}%
\usepackage{amsthm}%
\usepackage{mathrsfs}%
\usepackage{anyfontsize}%
\usepackage[title]{appendix}%
\usepackage{xcolor}%
\usepackage{textcomp}%
\usepackage{manyfoot}%
\usepackage{booktabs}%
\usepackage{algorithm}%
\usepackage{algorithmicx}%
\usepackage{algpseudocode}%
\usepackage{listings}%
\usepackage{enumerate}%
\usepackage{multirow}%
\let\orcidlogo\relax
\usepackage{orcidlink}

\theoremstyle{thmstyleone}%
\theoremstyle{thmstyletwo}%

\theoremstyle{thmstylethree}%

\begin{document}
\title[Article Title]{Extending Gate-Level Optimizations in TFHE: Efficient Ciphertext–Plaintext Arithmetic and Applications}


\author*[1]{\fnm{Faris Serdar} \sur{Taşel}\orcidlink{0000-0002-6671-8993}}\email{fst@cankaya.edu.tr}

\author[1]{\fnm{Ayşe Nurdan} \sur{Saran}\orcidlink{0000-0002-7148-0457}}\email{buz@cankaya.edu.tr}
\equalcont{These authors contributed equally to this work.}

\affil*[1]{\orgdiv{Department of Computer Engineering}, \orgname{Çankaya University}, \orgaddress{\street{Etimesgut}, \city{Ankara}, \postcode{06790},  \country{Türkiye}}}


\abstract{Fully Homomorphic Encryption (FHE) allows computation on encrypted data without decrypting it. In many cases, a client sends encrypted data (Ct) to a server, and calculations are done with unencrypted plaintext values (Pt), such as machine learning model weights. In Torus FHE (TFHE), almost every gate requires a costly bootstrapping operation. Gate-level optimizations in TFHE have focused on basic ciphertext-ciphertext (Ct-Ct) arithmetic, while ciphertext-plaintext (Ct-Pt) arithmetic has received less attention. A new Digit-Sum (DS) gate performs carry-free (Ct-Pt) addition and subtraction, and (Ct-Ct) negation, with a single bootstrapping operation. We also provide fast multiplication variants, optimized division for all operand combinations, and lower-cost multiplexer and conditional-swap primitives. Our OpenFHE implementations at 128, 192, and 256-bit security show that bootstrapping counts drop by up to $2.45\times$ for (Ct-Pt) arithmetic and $2.40\times$ for (Ct-Ct) primitives, and arithmetic-heavy operations run over $2.20\times$ faster by reducing costly bootstrapping. Compared with state-of-the-art frameworks, our designs reduce gate counts for every 64-bit arithmetic primitive and reduce (Ct-Ct) evaluations by over 51\% and (Ct-Pt) matrix multiplication by up to 81\% on composite workloads. Plaintext inputs can change at runtime without circuit re-synthesis, and noise analysis shows lower decryption failure probabilities than standard logic configurations.
}

\keywords{TFHE, ciphertext-plaintext arithmetic, bootstrapping optimization, homomorphic division, privacy-preserving computation}



\maketitle

\section{Introduction}\label{sec:intro}
Encryption methods successfully protect data during storage and transmission, however they encounter limitations during data processing. To perform computations on encrypted data, it must be decrypted, potentially exposing it to breaches, especially in untrusted cloud environments. Homomorphic Encryption (HE) was first studied by Rivest et al.~\cite{rivest1978}, to ensure data utility and privacy. HE enables specific mathematical operations to be performed directly on ciphertext, yielding encrypted results that, upon decryption, match the results of computations performed on the plaintext. 

For decades, Fully Homomorphic Encryption (FHE)—the ability to perform computations on encrypted data without decryption—was considered a theoretical holy grail. While standard Homomorphic Encryption (HE) supports only addition or multiplication, Fully Homomorphic Encryption (FHE) supports both simultaneously, enabling the evaluation of arbitrarily complex functions. The breakthrough came in 2009 with Gentry's demonstration~\cite{Gentry2009} that fully homomorphic calculation is mathematically feasible. Therefore, FHE moved from theoretical cryptography to practical applications in industry.

Fully Homomorphic encryption (FHE) is fundamental to secure cloud computing, privacy-preserving machine learning (PPML), and confidential data sharing, especially in highly regulated fields such as healthcare and finance. By allowing cloud servers to process sensitive information—such as genomic sequences or financial transactions—while keeping the data encrypted, FHE eliminates the trade-off between outsourcing computation and maintaining absolute data privacy.

The cryptographic community has developed specialized Full Homomorphic Encryption (FHE) schemes adapted to different computational models. The Brakerski-Gentry-Vaikuntanathan (BGV) scheme~\cite{Brakerski2011} and the Brakerski-Fan-Vercauteren (BFV) scheme ~\cite{brakerski2014} - \cite{fan2012}  have been introduced as precise modular arithmetic frameworks optimized for precise integer computations and SIMD (Single Instruction Multiple Data) operations. The Cheon-Kim-Kim-Song (CKKS) scheme \cite{cheon2019} approximates arithmetic that treats encryption noise as part of floating-point rounding errors. FHEW-like schemes \cite{ Chillotti2016,Chillotti2016b,Chillotti2017,ducas2015}, which optimize Boolean evaluations with faster bootstrapping for real-time logic circuits. These methods address entirely different data structures. The CKKS scheme is highly favored for data science and machine learning applications because it natively supports fixed-point arithmetic, treating ciphertexts as vectors of complex numbers and allowing approximate but highly efficient operations. Conversely, TFHE is optimized for exact Boolean circuit evaluations and lookup tables, providing rapid bitwise operations with remarkably small parameters.
Besides their structural differences, noise growth is the most fundamental cryptographic challenge in all schemes; each homomorphic operation adds a layer of statistical noise to the ciphertext. If this noise exceeds a critical threshold, the underlying data can sometimes be permanently corrupted, and, worst of all, decryption becomes impossible. To enable limitless computation, FHE relies on a process known as bootstrapping. Originally proposed by Gentry, bootstrapping homomorphically evaluates the scheme's decryption circuit using an encrypted version of the secret key. However, bootstrapping remains the primary bottleneck of FHE. It is an incredibly resource-intensive operation, typically requiring millions of times more clock cycles than a standard plaintext calculation. This astonishing computational overhead creates a critical need for algorithmic and hardware-level optimization. Without significant reductions in execution time and memory footprint, widespread adoption of FHE in real-time applications will remain limited. Recent research has shown that the computational overhead of bootstrapping can be significantly reduced by trading ciphertext compactness for amortized computation. Instead of refreshing each LWE ciphertext independently, several approaches pack multiple LWE ciphertexts into a larger Ring-LWE (RLWE) representation, perform a single bootstrapping operation~\cite{micciancio2018}, and subsequently recover the refreshed ciphertexts. Further studies in this direction~\cite{guimaraes2025,li2026batchboot,de2024} optimized packing and unpacking procedures, exploited ring automorphisms and efficient polynomial transforms, and developed sparse and batch-oriented bootstrapping methods that substantially improve throughput while accepting larger ciphertext representations as a trade-off. The selection of parameters in these types of schemes is intended to minimise the necessity for costly bootstrapping operations~\cite{Bergerat2025}. In this study, our main focus is not on designing an efficient bootstrapping method but on reducing the number of bootstraps.

This paper addresses these performance bottlenecks by optimizing arithmetic operations within the TFHE framework, focusing on reducing the number of bootstrapping operations while increasing computational efficiency. The current optimization literature typically addresses ciphertext-ciphertext (Ct-Ct) operations. In many practical settings, however, one operand is not encrypted. A common scenario is a client outsourcing computations on its confidential, encrypted data to a server, which performs them with publicly known or non-confidential plaintext parameters (Pt), such as the weights and biases of a machine learning model. Similarly, applying image processing filters—such as convolutional layers or linear transformation matrices—where the filter coefficients are publicly known allows the matrix to be directly multiplied with the encrypted data vector and in healthcare, where encrypted patient data are compared against publicly known clinical thresholds. We have therefore extended this to ciphertext-plaintext (Ct-Pt) operations, attempting to achieve significant speed gains by leveraging the asymmetry between the two operands. Since plaintext data does not contain cryptographic noise, homomorphic operations on plaintexts can bypass several intensive noise-management steps. Specifically, our contributions are:

\begin{itemize}
    \item First, we introduce a mathematically optimized computational pipeline that significantly reduces the latency of Ct-Pt arithmetic.
    \item Second, we extend our previous research on Ct-Ct evaluation by adapting algorithms for ciphertext division. Furthermore, we systematically investigate and optimize essential algorithmic primitives, specifically negation, multiplexers, and conditional swap operations.
    \item Finally, we demonstrate the practical efficacy of our optimizations through comprehensive benchmarking against state-of-the-art implementations of conventional Ct-Ct arithmetic, providing a rigorous comparative analysis of the achieved performance gains, reductions in bootstrapping overhead, and corresponding error levels.
\end{itemize}

\section{Preliminaries and Notation}
\subsection{Learning With Errors }
Modern Fully Homomorphic Encryption (FHE) schemes are built upon several closely related hardness assumptions and ciphertext representations. Among the most influential are the Learning With Errors (LWE) problem, its ring variant (RLWE), and the Gentry--Sahai--Waters (GSW) encryption framework, each providing different trade-offs between efficiency and homomorphic capabilities.

The Learning With Errors (LWE) problem serves as the computational foundation for numerous lattice-based cryptographic schemes. Given a secret vector
\[
\mathbf{s}\in\mathbb{Z}_q^n,
\]
an LWE sample consists of a pair $(\mathbf{a}, b)$ such that $
b=\langle \mathbf{a},\mathbf{s}\rangle + e \bmod q,
$
where $\mathbf{a}\in\mathbb{Z}_q^n$ is uniformly random and $e$ is sampled from a small error distribution, in most cases a gaussian \cite{Regev09}. Recovering $\mathbf{s}$ from many such noisy linear equations is believed to be computationally infeasible, even for quantum computers. To encrypt a message $m \in \mathbb{Z}_p$, where $p$ denotes the plaintext modulus, the message is scaled by $\Delta = \lfloor q/p \rfloor$ and added to the sample, giving the ciphertext $(\mathbf{a}, b)$ with
\[
b=\langle \mathbf{a},\mathbf{s}\rangle + \Delta m + e \bmod q .
\]
Decryption computes $b - \langle \mathbf{a},\mathbf{s}\rangle$ and rounds the result to the nearest multiple of $\Delta$, which succeeds as long as $|e| < \Delta/2$. Throughout this paper, we fix $p = 4$ for simplicity. LWE ciphertexts are compact and naturally support arithmetic over vectors, making them suitable for the representation of encrypted bits or small integers.

Ring Learning With Errors (RLWE) extends LWE by replacing vectors with polynomials in a quotient ring, defined as
$R_q=\mathbb{Z}_q[x]/(x^N+1)$
where $N$ is generally a power of two \cite{Lyubashevsky2013}. Instead of scalar inner products, encryption relies on polynomial multiplication.

In the Gentry--Sahai--Waters (GSW) cryptosystem, a ciphertext is represented as a matrix satisfying
\[
\mathbf{C}\mathbf{s}\approx \mu\,\mathbf{G}\mathbf{s},
\]
where $\mu$ is the encrypted message and $\mathbf{G}$ is the gadget matrix \cite{gentry2012fully}. This representation transforms ciphertext multiplication into matrix multiplication, enabling homomorphic multiplication without explicit key switching after every operation. GSW ciphertexts are larger than LWE ciphertexts, but their ring variant (RGSW) is particularly effective in bootstrapping, where it enables the blind rotation step underlying gate evaluation and programmable bootstrapping in FHEW- and TFHE-style schemes.

\subsection{TFHE (Fully Homomorphic Encryption over the Torus)}
 TFHE is a Boolean FHE scheme optimized for fast gate-by-gate evaluation. Instead of operating over modular integers, TFHE represents messages on the real torus
\[
\mathbb{T}=\mathbb{R}/\mathbb{Z},
\]
which enables highly efficient arithmetic and precise noise management. Its polynomial operations are performed over the negacyclic ring
\[
R_q=\mathbb{Z}_q[X]/(X^N+1),
\]
where the relation $X^N=-1$ replaces the usual cyclic relation $X^N=1$.  
TFHE integrates torus-based variants of LWE, RLWE, and GSW.
The core innovation of TFHE is programmable bootstrapping, in which a noisy TLWE ciphertext is refreshed via blind rotation using TGSW (Torus GSW) ciphertexts. TGSW ciphertexts act as encrypted control signals, conditionally applying negacyclic shifts without exposing sensitive data.  During this process, arbitrary lookup tables can be evaluated simultaneously with noise reduction, allowing every Boolean gate to be evaluated in constant depth while maintaining a nearly constant noise level. 
The interaction among  TRLWE, and TGSW enables TFHE to evaluate arbitrary Boolean functions with minimal noise accumulation, driving its efficiency in gate-level computations. 
Uses TGSW external products ($\text{TGSW} \times \text{TRLWE} \to \text{TRLWE}$) to evaluate lookup tables (LUTs) and arbitrary boolean/integer gates in milliseconds while simultaneously refreshing noise~\cite{Chillotti2016, Chillotti2016b, Chillotti2017}.

\subsection{Implementations of Logic Gates in TFHE}
The realization of boolean operations in the TFHE scheme relies primarily on adding ciphertexts homomorphically and multiplying them by scalars, eventually applying a bootstrapping step to evaluate the final output and manage error propagation. 

To illustrate how a Boolean gate can be realized, consider a two-input AND operation expressed as $c_1 \land c_2 = f_{\text{bs}}(c_1 + c_2, \text{LUT}_{\land})$.  To implement logic gates, the bootstrapping function, $f_{\text{bs}}$ which evaluates negacyclic LUTs is used. For convenience, these tables are typically modeled as integer mappings over a plaintext modulus of $p=4$. The procedure begins by encoding the underlying bits $m_1, m_2 \in \{0,1\}$ as fractions $m_1(q/4), m_2(q/4) \in \{0,q/4\}$. Homomorphically adding the corresponding ciphertexts produces an encryption of aggregate $(m_1+m_2)(q/4) \in \{0,q/4,q/2\}$ bounded by an error margin of $|q/8|$. The bootstrapping procedure maps this noisy addition to $q/8$ if it falls within the interval $[3q/8, 7q/8)$, and to $-q/8$ for the complementary interval $[-q/8, 3q/8)$. By subsequently adding $q/8$ to the intermediate result, the expected $0$ or $q/4$ encoding is recovered. In the underlying $p=4$ integer space, this negacyclic AND behavior is strictly captured by the mapping $\text{LUT}_{\land} = \{0 \to 0, 1 \to 0, 2 \to 1, 3 \to 1\}$.

Evaluating an OR gate follows an identical methodology, simply utilizing a shifted lookup table defined as $\text{LUT}_{\lor} = \{0 \to 0, 1 \to 1, 2 \to 1, 3 \to 0\}$, such that $c_1 \lor c_2 = f_{\text{bs}}(c_1 + c_2, \text{LUT}_{\lor})$. Because this paradigm computes outcomes based on ciphertext accumulation, it naturally extends to more advanced functions. A prominent example is the 3-input MAJORITY gate, which aggregates three distinct ciphertexts and filters the result through the standard AND table: $\text{MAJ}(c_1, c_2, c_3) = f_{\text{bs}}(c_1 + c_2 + c_3, \text{LUT}_{\land})$.

Operations like XOR and XNOR involve an intermediate scaling step: the accumulated ciphertext sum is multiplied by a factor of two prior to bootstrapping. Consequently, the XOR formulation becomes $c_1 \oplus c_2 = f_{\text{bs}}(2(c_1 + c_2), \text{LUT}_{\oplus})$, exploiting the table $\text{LUT}_{\oplus} = \{0 \to 0, 2 \to 1\}$, whereas its complement XNOR employs $\text{LUT}_{\overline{\oplus}} = \{0 \to 1, 2 \to 0\}$. Following this same scaling principle, a 3-input XOR gate can be efficiently evaluated by applying the identical XOR look-up table to twice the sum of three ciphertexts, formulated as $\text{XOR3}(c_1, c_2, c_3) = f_{\text{bs}}(2(c_1 + c_2 + c_3), \text{LUT}_{\oplus})$. In contrast, negating a ciphertext (the NOT gate) avoids the bootstrapping phase entirely because the mathematical inversion does not amplify the noise. A logical NOT is achieved directly by subtracting the target ciphertext from an error-free encryption of $q/4$, yielding the expression $\overline{c} = q/4 - c \pmod{q}$.

\section{Related Work}
\subsection{Synthesizing TFHE-friendly Circuits} 
We may examine circuit synthesis for Fully Homomorphic Encryption (FHE) in three main categories according to their primary optimization objectives: conventional synthesis-based approaches, FHE-aware compilation and execution, and bootstrapping-aware circuit synthesis.

In conventional optimization, these approaches generally reuse existing circuit synthesis and compiler optimization techniques rather than developing synthesis algorithms that explicitly account for the cryptographic characteristics of the underlying FHE scheme. Standard synthesis software, such as Yosys Open Synthesis, focuses on physical hardware development. These tools traditionally optimize hardware-oriented metrics such as physical area, power consumption, and circuit delay. However, their underlying cost models do not necessarily reflect the computational costs of homomorphic operations, particularly the cost of bootstrapping in TFHE. These objectives do not translate to the performance bottlenecks in FHE environments. We need to configure the logic synthesis tool to favor FHE-compatible gates by modeling each gate’s cost relative to others using area weights. For example, the multiplexer can be assigned twice the bs of a standard two-input gate, reflecting its roughly double latency compared to a typical gate. In~\cite{Gorantala2021}, Google Transpiler subsequently converts the optimized representation into Boolean circuits, then maps them to their homomorphic counterparts provided by the TFHE library. Its original synthesis methodology does not explicitly target reducing TFHE bootstrapping operations. Instead, it primarily relies on existing compiler-level and bit-level optimization techniques, and can evaluate multiple gates in parallel using interpreter mode. Similarly, Gouert and Tsoutsos \cite{romeo} proposed ROMEO, a framework that utilizes the Yosys synthesis suite to transform HDL descriptions into gate-level netlists. These netlists are subsequently translated into C/C++ programs that invoke the corresponding TFHE operations.

A second group of studies focuses on improving homomorphic evaluation by exploiting the computational primitives and execution characteristics of FHE schemes.   By exploiting programmable bootstrapping and circuit-level parallelism, HELM \cite{gouert2025helm} reduces the cost of homomorphic evaluation while maintaining the flexibility of HDL-based program descriptions. Unlike purely bit-oriented implementations, Concrete~\footnote{\url{https://github.com/zama-ai/concrete}}, developed by Zama, supports short-integer representations and lookup table evaluations, facilitating efficient nonlinear function evaluation alongside leveled arithmetic operations. Although these frameworks can also reduce bootstrapping requirements, their primary objective is broader than bootstrapping-aware Boolean circuit synthesis, encompassing efficient circuit representation, compilation, and execution. In ArctyrEX~\cite{arctyrex}, a multiplexer is assigned twice the area weight of a standard two-input gate to reflect its approximately twofold evaluation latency. In addition to FHE-aware circuit synthesis, ArctyrEX exploits circuit-level parallelism and multi-GPU scheduling to accelerate homomorphic circuit evaluation. These approaches demonstrate the advantages of incorporating FHE characteristics into compilation, circuit representation, and execution.

More recent research has shifted toward developing circuit synthesis methodologies specifically tailored to bootstrapping-aware circuit synthesis. FHEDA \cite{singh2024fheda} exploits multi-input Boolean gates, bootstrapping-free NOT operations, and customized standard cell libraries to reduce the number of bootstrapping operations. Extending the idea, Singh et al. \cite{singh2025efficient} represent Boolean circuits as Directed Acyclic Graphs (DAGs), identify suitable convex subgraphs, and replace them with functionally equivalent gate structures that require fewer bootstrapping operations. The framework also exploits composite gates, such as AND-XOR and OR-XOR. BOLT \cite{chaturvedi2026bolt}, proposed by Chaturvedi et al., uses a simulated annealing-based technology mapping strategy that considers the impact of circuit transformations on the critical path and prioritizes reductions in bootstrapping depth. FHEMIST \cite{singh2026fhemist} also represents FHE Boolean circuits as directed acyclic graphs and exploits the observation that two consecutive gates can be evaluated with a single bootstrapping operation under appropriate conditions, using Maximum Independent Set (MIS). To improve the scalability of MIS computation, the framework employs a GPU-accelerated recursive partitioning approach based on a simulated annealing-based Max-Cut solver. Taşel et al. \cite{tasel2025improved} propose  gate-level optimizations for fixed-point arithmetic operations, reducing bootstrapping requirements and investigating the associated error rates. Complementing this work,   ComputeFHE\cite{tacsel2026computefhe} is an open-source C++ library built on OpenFHE that addresses both the usability and computational efficiency of FHE by providing a user-friendly, high-level programming interface and incorporating optimized arithmetic building blocks.

Moreover, considerable research efforts have  focused on improving the usability and computational efficiency of FHE through the development of user-friendly C++ libraries and compilation frameworks including The Cingulata~\footnote{\url{https://github.com/cea-list/cingulata}} framework (formerly Armadillo\cite{armadillo}), E3 \cite{E3}  as well as  GPU-accelerated implementations such as nuFHE~\footnote{\url{https://github.com/nucypher/nufhe}},cuFHE~\footnote{\url{https://github.com/vernamlab/cuFHE}}, REDcuFHE~\footnote{\url{https://github.com/TrustworthyComputing/REDcuFHE}}, Morshed et al.\cite{morshed} .

\subsection{Standard Ciphertext-Ciphertext Arithmetic}
In the TFHE framework, fundamental arithmetic operations for $\ell$-bit fixed-point integers are systematically constructed by chaining basic logic gates into standard digital circuit components, primarily Half-Adders (HA) and Full-Adders (FA). An HA processes two input bits to produce a sum and a carry, mathematically defined as $\text{HA}_{\text{sum}}(a, b) = a \oplus b$ and $\text{HA}_{\text{carry}}(a, b) = a \land b$. Because it relies on two distinct logic gates, an HA consumes two bootstrapping operations. In contrast, an FA accommodates three inputs (two operands and a carry-in, $c$) to evaluate both a sum and a carry-out. By defining an intermediate sum $s = a \oplus b$, the FA outputs are formulated as $\text{FA}_{\text{sum}}(a, b, c) = s \oplus c$ and $\text{FA}_{\text{carry}}(a, b, c) = (a \land b) \lor (s \land c)$. This architecture requires five logic gates, directly translating to five bootstrapping operations per FA instance. These modular blocks act as the underlying infrastructure for all higher-level arithmetic.

Building upon these adders, standard $\ell$-bit addition (ADD) is realized through a ripple-carry architecture that utilizes a single HA for the least significant bit and $\ell-1$ FAs for the subsequent bits, resulting in a baseline computational cost of $5\ell-3$ bootstrappings. Depending on the need for carry-in or carry-out bits, variants like add-with-carry (ADDC) and add-without-carry (ADDNC) adjust this cost to $5\ell$ and $5\ell-6$, respectively. Subtraction (SUB) evaluates at the exact same computational expense as addition; it simply inverts the bits of the subtrahend ($\overline{b_i}$) beforehand, a logical NOT operation that comes at no bootstrapping cost. Furthermore, computing the negation of a signed number (NEG) via two's complement evaluates $0 - \mathbf{a}$. Since the first operand is composed entirely of zeros, the full-adders can be effectively simplified, dropping the bootstrapping requirement down to just $2\ell-3$.

Relational and multiplicative circuits exhibit more varied complexities. Equality checks (CEQ) aggregate bitwise XNOR comparisons using AND gates, requiring $2\ell-1$ bootstrappings. Magnitude comparisons, such as the greater-than operator (CGT), isolate the carry propagation logic from subtraction without calculating the final difference, executing in $4\ell-3$ operations. Finally, multiplication is handled via a traditional shift-and-add paradigm. A full-multiplication (FULLMUL) that preserves the entire $2\ell$-bit unsigned product requires a heavy $6\ell^2-8\ell$ bootstrappings. However, practical implementations often favor a truncated $\ell$-bit multiplication (MUL) that inherently supports signed integers and mitigates the overhead, capping the cost at $3\ell^2-8\ell+8$ bootstrappings \cite{tasel2025improved}.

\subsection{Optimized Ciphertext-Ciphertext Arithmetic}
To minimize the substantial bootstrapping overhead in basic arithmetic circuits, logic gates with multiple inputs can be utilized. This enables the construction of an optimized Full-Adder ($\text{FA}^{*}$) where the sum and carry are computed directly via $\text{FA}_{\text{sum}}^{*}(a, b, c) = \text{XOR3}(a, b, c)$ and $\text{FA}_{\text{carry}}^{*}(a, b, c) = \text{MAJ}(a, b, c)$. This strategic substitution drastically reduces the computational cost of a full-adder from five bootstrappings down to just two.

In order to optimize multiplication, a specialized Multiply-Add (MA) operation has been introduced to evaluate $m_1 m_2 + m_3$, effectively fusing an AND gate with an HA. The sum and carry components of the MA operation are formulated as $\text{MA}_{\text{sum}}(c_1, c_2, c_3) = f_{\text{bs}}(c_1 + c_2 + 2c_3, \text{LUT}_{\land})$ and $\text{MA}_{\text{carry}}(c_1, c_2, c_3) = f_{\text{bs}}(\text{MA}_{\text{sum}}(c_1, c_2, c_3) - c_3, \text{LUT}_{\land})$. By combining these evaluations, the MA block requires only two bootstrappings instead of the three required by a discrete AND and HA cascade.

Integrating these optimized blocks ($\text{XOR3}$, $\text{FA}^{*}$, $\text{MA}$, and $\text{MAJ}$) yields significant efficiency gains across all fundamental arithmetic operations. For $\ell$-bit numbers, costs of standard addition and subtraction operations drop to $2\ell$ bootstrappings. Inequality comparisons, such as the greater-than operator (CGT), are simplified by employing a majority-gate recursion defined by $c_i = \text{MAJ}(a_i, \overline{b_i}, c_{i-1})$, which reduces the comparison cost to exactly $\ell$ bootstrappings. Finally, the optimized components significantly reduce multiplication circuit overhead, bringing the full-multiplication (FULLMUL) algorithm down to $3\ell^2 - 3\ell$ bootstrappings and dropping the practically favored truncated multiplication (MUL) to $\frac{3}{2}\ell^2 - \frac{5}{2}\ell + 2$ operations.

For a comprehensive description of the standard and optimized Ct-Ct operations, we refer the reader to our previous work \cite{tasel2025improved}.

\section{Ciphertext-Plaintext Arithmetic using 2-input Logic Gates}\label{sec:ctpt_arithmetic_2input}
Building upon the established Ct-Ct operations, we investigate how standard homomorphic arithmetic operations can be simplified when evaluated between a ciphertext and a plaintext, and how this simplification yields a reduction in bootstrapping requirements. In this section, we focus on the logical simplification of 2-input gates and the resulting reduction in the complexity of addition, subtraction, multiplication, and division operations.

Unlike their pure Ct-Ct counterparts, fundamental 2-input logic operations evaluated between a ciphertext and a known plaintext do not require bootstrapping. For instance, logical evaluations involving a ciphertext $c$ and a plaintext bit resolve trivially as $c \land 0 = 0$, $c \land 1 = c$, and similarly, $c \lor 0 = c$ and $c \lor 1 = 1$. Consequently, subjecting a ciphertext to a logical operation with a known plaintext value incurs no additional computational overhead. Moreover, since the XOR operation satisfies $c \oplus 0 = c$ and $c \oplus 1 = \overline{c}$, and the homomorphic NOT operation does not require a bootstrapping procedure, Ct-Pt XOR operations become effectively cost-free.

Leveraging the aforementioned simplifications, the half-adder (HA) operations reduce to $\text{HA}_{\text{sum}}(c, 0) = c$ and $\text{HA}_{\text{sum}}(c, 1) = \overline{c}$, while the carry computations simplify to $\text{HA}_{\text{carry}}(c, 0) = 0$ and $\text{HA}_{\text{carry}}(c, 1) = c$. It should be noted that while $\text{HA}_{\text{sum}}$ yields a ciphertext output, $\text{HA}_{\text{carry}}$ produces either a plaintext or a ciphertext.

On the other hand, since the FA is a 3-input component, it introduces scenarios involving the addition of either two ciphertexts and one plaintext, or one ciphertext and two plaintexts. More explicitly, the sum outputs are evaluated as $\text{FA}_{\text{sum}}(c, 0, 0) = \text{FA}_{\text{sum}}(c, 1, 1) = c$ and $\text{FA}_{\text{sum}}(c, 0, 1) = \text{FA}_{\text{sum}}(c, 1, 0) = \overline{c}$. For the carry bit, $\text{FA}_{\text{carry}}(c, 0, 0) = 0$ and $\text{FA}_{\text{carry}}(c, 1, 1) = 1$ yield plaintext values, whereas $\text{FA}_{\text{carry}}(c, 0, 1) = \text{FA}_{\text{carry}}(c, 1, 0) = c$ produces a ciphertext. As demonstrated, the HA and the FA with a single ciphertext input do not require any bootstrapping operations. However, an FA operating on two ciphertext inputs consistently generates ciphertext outputs and necessitates one bootstrapping procedure for each of the sum and carry evaluations. That is, given two ciphertexts $c_1$ and $c_2$, these operations simplify to $\text{FA}_{\text{sum}}(c_1, c_2, 0) = c_1 \oplus c_2$, $\text{FA}_{\text{sum}}(c_1, c_2, 1) = \overline{c_1 \oplus c_2}$, $\text{FA}_{\text{carry}}(c_1, c_2, 0) = c_1 \land c_2$, and $\text{FA}_{\text{carry}}(c_1, c_2, 1) = c_1 \lor c_2$.

\begin{table}[htbp]
    \centering
    \caption{Summary of Half-Adder (HA) and Full-Adder (FA) Operations Under Ct-Pt Optimizations}
    \label{tab:adder_optimizations}
    \begin{tabular}{lllll}
        \toprule
        \textbf{Component} & \textbf{Inputs} & \textbf{Sum Output} & \textbf{Carry Output} & \textbf{Bootstrapping} \\
        \midrule
        \multirow{2}{*}{Half-Adder (HA)} 
            & $(c, 0)$ & $c$ & $0$ & $-$ \\
            & $(c, 1)$ & $\overline{c}$ & $c$ & $-$ \\
        \midrule
        \multirow{4}{*}{Full-Adder (FA)} 
            & $(c, 0, 0)$ or $(c, 1, 1)$ & $c$ & $0$ or $1$ & $-$ \\
            & $(c, 0, 1)$ or $(c, 1, 0)$ & $\overline{c}$ & $c$ & $-$ \\
            & $(c_1, c_2, 0)$ & $c_1 \oplus c_2$ & $c_1 \land c_2$ & $1$ (per output) \\
            & $(c_1, c_2, 1)$ & $\overline{c_1 \oplus c_2}$ & $c_1 \lor c_2$ & $1$ (per output) \\
        \bottomrule
    \end{tabular}
\end{table}
As summarized in the Table~\ref{tab:adder_optimizations}, leveraging Ct-Pt simplifications yields distinct performance profiles for arithmetic building blocks. For a Half-Adder (HA) and any Full-Adder (FA) configuration involving at most a single ciphertext input, operations reduce to lightweight plaintext-dependent routing, negation, or constant outputs, thereby bypassing any bootstrapping requirements.
Conversely, when an FA operates on two ciphertext inputs ($c_1$ and $c_2$), the evaluation involves Ct-Ct interactions. These cases consistently generate ciphertext outputs and require a bootstrapping procedure for each sum and carry evaluation to manage noise growth, resulting in standard gate-level overheads.

\subsection{Ciphertext-Plaintext Addition and Subtraction}\label{sec:addsub}
The baseline addition (ADD) and subtraction (SUB) operations between a ciphertext and a plaintext are derived by simplifying the ripple-carry approach through the aforementioned logical simplifications. Let $\mathbf{a} = (a_{\ell-1}, a_{\ell-2}, \dots, a_0)$ and $\mathbf{b} = (b_{\ell-1}, b_{\ell-2}, \dots, b_0)$ denote an $\ell$-bit ciphertext and an $\ell$-bit plaintext, respectively, where $a_{\ell-1}$ and $b_{\ell-1}$ represent the most significant bits (MSBs). The sum is formulated as $\mathbf{a}+\mathbf{b} = (s_{\ell-1}, s_{\ell-2}, \dots, s_0)$, such that the intermediate sum bits are given by $s_i = \text{FA}_{\text{sum}}(a_i, b_i, c_{i-1})$ and the carry bits are evaluated as $c_i = \text{FA}_{\text{carry}}(a_i, b_i, c_{i-1})$ for $i > 0$. Exceptionally, the least significant bit (LSB) of the sum is computed as $s_0 = \text{HA}_{\text{sum}}(a_0, b_0)$, with its corresponding carry bit given by $c_0 = \text{HA}_{\text{carry}}(a_0, b_0)$.

Since the bootstrapping requirement of the FA is contingent on the plaintext value, the bit configuration of the operand $\mathbf{b}$ dictates the total number of bootstrapping operations. Because the initial bit is computed using an HA, its evaluation does not necessitate any bootstrapping. However, the addition of each subsequent bit requires two bootstrapping operations—one for the sum and one for the carry. Therefore, the final number of bootstrapping operations required to compute the total sum is twice the difference between $\ell - 1$ and the index of the least significant bit with a value of $1$ in the plaintext operand $\mathbf{b}$. In other words, the total bootstrapping count evaluates exactly to $2(\ell - 1 - \min(\{i \mid b_i = 1\}))$. Thus, if the LSB of the plaintext is $1$ (i.e., $b_0 = 1$), the process incurs the maximum possible bootstrapping cost, which is $2(\ell - 1)$.  Conversely, if only the MSB is $1$ and all other bits are $0$, or if all bits are entirely $0$, the required number of bootstrapping operations is zero.

As for the subtraction operation, evaluating $\mathbf{a}-\mathbf{b}$ is equivalent to $\mathbf{a} + (-\mathbf{b})$. Therefore, it fundamentally consists of adding the ciphertext $\mathbf{a}$ to the negated plaintext $\mathbf{b}$, and the computational cost associated with the addition operation remains strictly applicable. Conversely, to compute $\mathbf{b}-\mathbf{a}$, it is necessary to invert the bits of $\mathbf{a}$ (i.e., $\overline{a_i}$) and apply the standard addition procedure, with the exception that the carry bit corresponding to the LSB must be calculated differently as $c_0 = \overline{a_0} \lor b_0$. Because the logical inversion of ciphertext bits does not incur any bootstrapping overhead, the total bootstrapping requirement for subtraction operations is exactly identical to that of the addition process.

The ADD and SUB operations described above produce a final carry bit alongside the sum of the most significant bit (MSB). In scenarios where this final carry-out bit is unnecessary, one can define add-without-carry (ADDNC) and subtract-without-carry (SUBNC) variants by omitting the final $\text{FA}_{\text{carry}}$ evaluation. By discarding this component, these operations incur a cost of one less bootstrapping operation compared to their carry-producing counterparts (i.e., ADD and SUB). Furthermore, add-with-carry (ADDC) and subtract-with-carry (SUBC) operations can be formulated to incorporate a previously generated carry-in bit by replacing the HA used for the LSB evaluation with an FA. If this incoming carry bit is provided as an encrypted ciphertext, these variants necessitate one additional bootstrapping operation. Following the same design rationale, hybrid variants that accept a carry-in but do not generate a carry-out (ADDCNC and SUBCNC) can be constructed analogously.

\subsection{Ciphertext-Plaintext Multiplication}\label{sec:mul}
The baseline multiplication method for computing the product of a ciphertext and a plaintext relies on the shift-and-add approach. The multiplication of an $\ell$-bit ciphertext $\mathbf{a}$ and an $\ell$-bit plaintext $\mathbf{b}$ yields a $2\ell$-bit product denoted as $\mathbf{a} \cdot \mathbf{b} = (p_{2\ell-1}, p_{2\ell-2}, \dots, p_0)$, where $p_{2\ell-1}$ represents the most significant bit (MSB). This algorithm involves multiplying the ciphertext $\mathbf{a}$ by each bit of the plaintext $\mathbf{b}$ (i.e., $b_i$ for $0 \leq i < \ell$) to generate intermediate partial products $\mathbf{a} \cdot b_i = (a_{\ell-1} b_i, a_{\ell-2} b_i, \dots, a_0 b_i)$, and subsequently computing their shifted sum: $\mathbf{a} \cdot \mathbf{b} = \sum_{i=0}^{\ell-1} 2^i (\mathbf{a} \cdot b_i)$.

Because $b_i$ is a plaintext bit, generating these intermediate products reduces to two trivial cases that do not require any bootstrapping: $\mathbf{a} \cdot 0 = \mathbf{0}$ and $\mathbf{a} \cdot 1 = \mathbf{a}$. Consequently, for positional indices where the plaintext bit is $1$ (i.e., $b_i = 1$), the ciphertext $\mathbf{a}$ is logically left-shifted by $i$ positions and added to the accumulating total. This shift operation itself incurs no bootstrapping cost. However, summing the aligned bits of these intermediate products requires the use of ADD operations that execute Ct-Ct additions. The total bootstrapping overhead in this process depends on the number of $1$ bits in the plaintext and their relative proximity, which can be calculated algorithmically\footnote{\url{https://github.com/fstasel/compute-fhe/blob/674e75fd7d85324b62ecd4f075a29b9c0af9df4d/src/core/ALUStandard.cpp##L815}}. Considering the worst-case scenario (i.e., all plaintext bits are $1$), accumulating the $\ell$-bit intermediate products $\ell-1$ times requires $\ell-1$ distinct $\ell$-bit ADD operations. Since the Ct-Ct ADD process involves $5\ell-3$ gates (based on the fundamental full-adder implementation \cite{tasel2025improved}), the total number of bootstrapping operations—excluding the computation of the final carry bit—is bounded by $(5\ell-3)(\ell-1) - 3 = 5\ell^2 - 8\ell$.

A relatively lightweight multiplication variant (MUL)—widely adopted in standard programming languages—truncates the product to the original operand length. In this approach, $\mathbf{a} \cdot \mathbf{b}$ yields an $\ell$-bit result, natively supporting both signed and unsigned integers by omitting the computation of the higher-order $\ell$ bits (i.e., $(p_{2\ell-1}, p_{2\ell-2}, \dots, p_\ell)$). As the bits that overflow during the logical left-shifts of $\mathbf{a}$ are discarded, the effective bit length of each subsequent partial product decreases. Consequently, this method requires Ct-Ct add-without-carry (ADDNC) operations \cite{tasel2025improved} with fewer bits compared to full multiplication. Similar to the FULLMUL operation, the exact bootstrapping overhead of this variant can be evaluated algorithmically\footnote{\url{https://github.com/fstasel/compute-fhe/blob/674e75fd7d85324b62ecd4f075a29b9c0af9df4d/src/core/ALUStandard.cpp##L867}}. In the worst-case scenario, the total number of bootstrapping operations required by the MUL process is strictly bounded by $\frac{5}{2}\ell^2 - \frac{17}{2}\ell + 8$, which corresponds to the total cost of performing ADDNC operations of decreasing lengths, ranging from $\ell-1$ bits down to $1$ bit.

\subsection{Fast Ciphertext-Plaintext Multiplication}\label{sec:fastmul}
In the multiplication operations described in Section \ref{sec:mul}, each $1$ bit in the plaintext operand requires an additional homomorphic addition. Therefore, the computational load of the multiplication can be mitigated by reducing the number of $1$ bits (i.e., the Hamming weight of the multiplier). To achieve this in the FULLMUL operation, the plaintext multiplier $\mathbf{b}$ can be replaced by its two's complement, denoted as $\hat{\mathbf{b}}$. Since $\mathbf{b}$ is an $\ell$-bit integer, it can be mathematically expressed as $\mathbf{b} = 2^\ell - \hat{\mathbf{b}}$. Consequently, the product is reformulated as $\mathbf{a} \cdot \mathbf{b} = \mathbf{a} \cdot (2^\ell - \hat{\mathbf{b}}) = \mathbf{a} \cdot 2^\ell - \mathbf{a} \cdot \hat{\mathbf{b}}$.

The term $\mathbf{a} \cdot 2^\ell$ in this equation corresponds to an $\ell$-bit logical left-shift of $\mathbf{a}$, which incurs no bootstrapping cost. The latter term, $\mathbf{a} \cdot \hat{\mathbf{b}}$, is evaluated using the standard FULLMUL procedure and subsequently subtracted from the shifted first term. Because this substitution introduces an explicit subtraction operation, the approach is advantageous only if the evaluation of $\mathbf{a} \cdot \hat{\mathbf{b}}$ yields a sufficient reduction in bootstrapping operations to offset the subtraction overhead. Thus, an adaptive and lossless optimization variant (FULLMUL\_FAST) can be constructed by calculating and comparing the exact bootstrapping costs of both the direct and the complement-based approaches, dynamically executing the method with the lower computational overhead. The effective computational savings achieved by this method are discussed in Section \ref{sec:results}.

The MUL variant can also be reformulated using a similar approach. Because the higher-order $\ell$ bits must be discarded, the multiplication can be evaluated modulo $2^\ell$ and mathematically expressed as $\mathbf{a} \cdot \mathbf{b} \pmod{2^\ell} \equiv \mathbf{a} \cdot 2^\ell - \mathbf{a} \cdot \hat{\mathbf{b}} \pmod{2^\ell} \equiv -\mathbf{a} \cdot \hat{\mathbf{b}} \pmod{2^\ell} \equiv (2^\ell - \mathbf{a}) \cdot \hat{\mathbf{b}} \pmod{2^\ell}$. This procedure (MUL\_FAST) is effectively the $\ell$-bit multiplication of the two's complement of the ciphertext $\mathbf{a}$ by the two's complement of the plaintext $\mathbf{b}$ (denoted as $\hat{\mathbf{b}}$). As with the FULLMUL\_FAST operation, this substitution introduces an additional two's complement evaluation (i.e., computing $\mathbf{0} - \mathbf{a}$, which is inherently a plaintext-ciphertext subtraction). Consequently, the same computational trade-offs apply to this variant, necessitating a dynamic cost analysis to ensure that the reduction in additions offsets the overhead of negation.

\subsection{Ciphertext-Plaintext Comparison}
The equality operator (CEQ) can be straightforwardly implemented by performing a bitwise comparison between an $\ell$-bit ciphertext $\mathbf{a}$ and a plaintext $\mathbf{b}$ using XNOR gates, and subsequently aggregating the outputs via AND gates. Formally, this evaluates to $e = (\overline{a_0 \oplus b_0}) \land (\overline{a_1 \oplus b_1}) \land \dots \land (\overline{a_{\ell-1} \oplus b_{\ell-1}})$. Because the XNOR operation evaluates a Ct-Pt pair, it does not require bootstrapping. Consequently, the computational cost of this operator is entirely dictated by the $\ell-1$ AND gates, resulting in exactly $\ell-1$ bootstrapping operations. A similar logic applies to the inequality operator (CNEQ). For CNEQ, the XNOR gates are replaced by XOR gates, and the AND gates are substituted with OR gates, yielding an identical bootstrapping cost.

On the other hand, the Ct-Pt less-than-or-equal-to comparison (CLTEQ), denoted as $\mathbf{a} \leq \mathbf{b}$, exhibits a significant structural simplification. The intermediate bits $c_i$ can be formulated recursively as follows:
\[
c_i = \begin{cases}
c_{i-1} \land \overline{a_i} & \text{if } b_i = 0, \\
c_{i-1} \lor \overline{a_i} & \text{if } b_i = 1,
\end{cases}
\]
with the initial base case defined as:
\[
c_0 = \begin{cases}
\overline{a_0} & \text{if } b_0 = 0, \\
1 & \text{if } b_0 = 1.
\end{cases}
\]

Because the evaluation of the initial term $c_0$ involves only a logical inversion or a constant, it does not require any bootstrapping. Therefore, the total bootstrapping cost of the CLTEQ operation $(c_{\ell-1})$ is strictly dependent on the configuration of the plaintext bits $b_i$, requiring at most $\ell-1$ bootstrapping operations. In the extreme case where all plaintext bits are $1$ (i.e., $\mathbf{b}$ represents the maximum possible value, trivially satisfying $\mathbf{a} \leq \mathbf{b}$), the result always evaluates to $1$ and requires zero bootstrapping. The exact number of bootstrapping operations is precisely determined by subtracting the index of the least significant $0$ bit in the plaintext from $\ell - 1$, which can be mathematically expressed as $\ell - 1 - \min(\{i \mid b_i = 0\})$.

By leveraging the implementation of an available comparison operator, the remaining comparison operators can be straightforwardly derived through simple transformations, such as reversing the order of the operands and/or logically inverting the final output.

\subsection{Ciphertext-Plaintext Division}\label{sec:div}
The baseline division (DIV) algorithm relies on the traditional shift-and-subtract approach (often referred to as restoring division). In this method, the divisor is conditionally subtracted from a segment of the dividend. If the subtraction is valid (i.e., yields a non-negative result), a $1$ bit is appended to the quotient; otherwise, the previous state is restored, and a $0$ bit is placed in the quotient \cite{stallings2010computer}. Because this technique requires reverting the subtraction conditionally based on the result, it inherently involves a multiplexing operation. To avoid the high computational cost of multiplexing in the homomorphic domain, the division process can be reduced to a sequence of comparison, masking, and subtraction operations.

Let $\mathbf{a}$ denote the $\ell$-bit ciphertext dividend, $\mathbf{b}$ the $\ell$-bit plaintext divisor, and $\mathbf{r}$ (initialized to $\mathbf{0}$) the $\ell$-bit remainder. The division proceeds as follows:
\begin{enumerate}[(I)]
    \item The $2\ell$-bit concatenated register $(\mathbf{r}, \mathbf{a}) = (r_{\ell-1}, \dots, r_0, a_{\ell-1}, \dots, a_0)$ is logically shifted left by one position. This operation transfers the most significant bit (MSB) of $\mathbf{a}$ into the least significant bit (LSB) of $\mathbf{r}$.
    \item The comparison $\mathbf{b} \leq \mathbf{r}$ is evaluated, and the boolean result sets the LSB of the quotient via $a_0 \gets (\mathbf{b} \leq \mathbf{r})$, setting $a_0$ to either $0$ or $1$.
    \item The remainder is updated via $\mathbf{r} \gets \mathbf{r} - (a_0 \land \mathbf{b})$. This effectively subtracts $\mathbf{b}$ from $\mathbf{r}$ only if the preceding comparison holds true.
    \item Steps (I), (II), and (III) are repeated $\ell$ times.
\end{enumerate}
Upon completion of these iterations, the register $\mathbf{a}$ yields the final quotient, while $\mathbf{r}$ holds the remainder.

The operations of division and remainder computation are considerably more expensive than multiplication. During each iteration, an $\ell$-bit Ct-Pt comparison and a Ct-Ct subtract-without-carry (SUBNC) operation are executed. This SUBNC procedure requires $5\ell - 6$ bootstrapping operations \cite{tasel2025improved}. The comparison necessitates at most $\ell - 1$ bootstrappings, whereas the Ct-Pt masking operation ($a_0 \land \mathbf{b}$) is completely cost-free. Consequently, the total bootstrapping cost for this division process is strictly bounded by $6\ell^2 - 7\ell$. However, because the number of ciphertext bits within the remainder register $\mathbf{r}$ gradually increases during the shift operation of each iteration, and the masking process does not consistently produce ciphertext bits at every digit, the actual computational cost typically hovers around half of this theoretical upper bound (see Section \ref{sec:results}).

The computational overhead escalates further when the dividend ($\mathbf{a}$) is a plaintext and the divisor ($\mathbf{b}$) is a ciphertext. In this scenario, the comparison transforms into a Ct-Ct evaluation, which incurs a cost of $4\ell - 3$ bootstrappings \cite{tasel2025improved}. Additionally, the masking operation introduces an overhead of $\ell$ bootstrapping operations per iteration. Under these conditions, the total cost of the division is upper-bounded by $10\ell^2 - 9\ell$ bootstrapping operations.

\section{Optimized Ciphertext-Plaintext Arithmetic}\label{sec:opt_ctpt}
To reduce bootstrapping overhead and optimize fundamental arithmetic operations in TFHE, we introduce and integrate supplementary logical operations. Although employing multi-input logic gates (such as 3-input or 4-input variants) theoretically reduces the total gate count of an arithmetic circuit, it exhibits notable compatibility constraints. Specifically, the encryption of binary messages necessitates a plaintext space of $p=4$ for 2-input gates, majority gate, and CMUX circuitry, whereas other standard 3-input gates require $p=6$. This fundamental parameter discrepancy inherently precludes the execution of these distinct gate types within the same circuit. To address this limitation, our optimization strategy operates exclusively within the $p=4$ plaintext space which preserves the ability to leverage fundamental gates and other utilities.

\subsection{Optimized Ciphertext-Plaintext Addition and Subtraction}\label{sec:optaddsub}
As discussed in Section \ref{sec:ctpt_arithmetic_2input}, the addition operation incurs a computational cost that depends on the bootstrapping requirements of the FA. When the FA receives a plaintext bit of $1$ as input, the generated carry bit becomes a ciphertext. Consequently, the computation of the subsequent bit transforms into an addition involving two ciphertexts and one plaintext. From this point onward, the FA requires one bootstrapping operation each to generate the sum and carry bits for all remaining positions.

To mitigate this bootstrapping overhead, we can define an addition operation that eliminates the need to explicitly compute intermediate carry bits. To this end, we introduce a Digit-Sum (DS) operation that takes two consecutive ciphertext bits and the most recently computed sum bit as inputs:
\[
\text{DS}(a_i, a_{i-1}, s_{i-1}) = f_{\text{bs}}(2a_i - a_{i-1} + s_{i-1}, \text{LUT}_{\land})
\]
where $a_i$ denotes the $i$-th ciphertext bit and $s_i$ denotes the $i$-th sum bit. The DS operation directly produces the sum bit (i.e., $s_i$) for the specific case where the associated plaintext bits are $0$. Thus, the sum component of the full adder, which must account for all possible plaintext states, can be reformulated as $\text{FA}^*_{\text{sum}}$ to generate $s_i$ without requiring the carry-in bit from the previous position:
\[
s_i = \text{FA}^*_{\text{sum}}(a_i, a_{i-1}, b_i, b_{i-1}, s_{i-1}) = b_i \oplus \text{DS}(a_i \oplus b_{i-1}, a_{i-1} \oplus b_{i-1}, s_{i-1} \oplus b_{i-1})
\]

It should be noted that the XOR operations in this formulation are exclusively evaluated between ciphertexts ($a_i, a_{i-1}, \text{ and } s_{i-1}$) and plaintexts ($b_i \text{ and } b_{i-1}$), and thus incur no bootstrapping cost. The sole computational expense arises from the bootstrapping function within the DS operation itself. As a result, this optimized procedure requires only one bootstrapping operation per bit. The truth table for this process is given in Table \ref{tab:fasum_comparison}.

The logical simplifications established in the standard approach remain fully applicable to this variant. More explicitly, cost-free HA and FA operations can be utilized up to the index where $b_i = 1$. For all subsequent bit positions, $\text{FA}^*_{\text{sum}}$ is employed to compute the sum, entirely bypassing the evaluation of $\text{FA}_{\text{carry}}$. The total number of required bootstrapping operations is given by the formula $\ell - 1 - \min(\{i \mid b_i = 1\})$. Consequently, the addition of two $\ell$-bit integers necessitates at most $\ell - 1$ bootstrappings. Consistent with the prior approach, if only the MSB is $1$ (i.e., $b_{\ell-1} = 1$) and all other bits are $0$, or if all bits are entirely $0$, the addition process requires zero bootstrapping operations.

The operation described above inherently corresponds to an add-without-carry (ADDNC), as the $\ell$-bit addition process does not yield a final carry-out bit. However, this method can also be employed for a standard ADD operation since a final carry bit is not required for chaining into subsequent add-with-carry (ADDC) operations. Nevertheless, if the explicit generation of a final carry-out bit is strictly necessary, it incurs the cost of one additional bootstrapping operation. This final carry bit, denoted as $c_{\ell-1}$, can be evaluated using the following logic based on the last bit of input and sum:
\[
c_{\ell-1} = \begin{cases}
a_{\ell-1} \land \overline{s_{\ell-1}} & \text{if } b_{\ell-1} = 0, \\
a_{\ell-1} \lor \overline{s_{\ell-1}} & \text{if } b_{\ell-1} = 1.
\end{cases}
\]

For the other addition variants (ADDC and ADDCNC), the only required modification is to evaluate the initial bit position using the standard $\text{FA}_{\text{sum}}$ function. For all subsequent bit positions, the optimized $\text{FA}^*_{\text{sum}}$ function can continue to be utilized.

Furthermore, the optimized subtraction operation and its associated variants (SUB, SUBC, SUBNC, and SUBCNC) can be implemented directly by applying the exact operand manipulations discussed in the standard approach, requiring no additional structural modifications.

\begin{table}[h!]
\centering
\caption{Truth table comparing the standard full adder sum ($\text{FA}_{\text{sum}}$) and the optimized variant ($\text{FA}^*_{\text{sum}}$).}
\label{tab:fasum_comparison}
\begin{tabular}{ccccccccc}
\toprule
$a_i$ & $b_i$ & $a_{i-1}$ & $b_{i-1}$ & $s_{i-1}$ & $V$\footnotemark[1] & $\text{DS}$ & $\text{FA}_{\text{sum}}$ & $\text{FA}^*_{\text{sum}}$ \\ 
\midrule
0 & 0 & 0 & 0 & 0 &  0 & 0 & 0 & 0 \\
0 & 0 & 0 & 0 & 1 &  1 & 0 & 0 & 0 \\
0 & 0 & 0 & 1 & 0 &  2 & 1 & 1 & 1 \\
0 & 0 & 0 & 1 & 1 &  1 & 0 & 0 & 0 \\
0 & 0 & 1 & 0 & 0 & -1 & 1 & 1 & 1 \\
0 & 0 & 1 & 0 & 1 &  0 & 0 & 0 & 0 \\
0 & 0 & 1 & 1 & 0 &  3 & 1 & 1 & 1 \\
0 & 0 & 1 & 1 & 1 &  2 & 1 & 1 & 1 \\
\addlinespace
0 & 1 & 0 & 0 & 0 &  0 & 0 & 1 & 1 \\
0 & 1 & 0 & 0 & 1 &  1 & 0 & 1 & 1 \\
0 & 1 & 0 & 1 & 0 &  2 & 1 & 0 & 0 \\
0 & 1 & 0 & 1 & 1 &  1 & 0 & 1 & 1 \\
0 & 1 & 1 & 0 & 0 & -1 & 1 & 0 & 0 \\
0 & 1 & 1 & 0 & 1 &  0 & 0 & 1 & 1 \\
0 & 1 & 1 & 1 & 0 &  3 & 1 & 0 & 0 \\
0 & 1 & 1 & 1 & 1 &  2 & 1 & 0 & 0 \\
\addlinespace
1 & 0 & 0 & 0 & 0 &  2 & 1 & 1 & 1 \\
1 & 0 & 0 & 0 & 1 &  3 & 1 & 1 & 1 \\
1 & 0 & 0 & 1 & 0 &  0 & 0 & 0 & 0 \\
1 & 0 & 0 & 1 & 1 & -1 & 1 & 1 & 1 \\
1 & 0 & 1 & 0 & 0 &  1 & 0 & 0 & 0 \\
1 & 0 & 1 & 0 & 1 &  2 & 1 & 1 & 1 \\
1 & 0 & 1 & 1 & 0 &  1 & 0 & 0 & 0 \\
1 & 0 & 1 & 1 & 1 &  0 & 0 & 0 & 0 \\
\addlinespace
1 & 1 & 0 & 0 & 0 &  2 & 1 & 0 & 0 \\
1 & 1 & 0 & 0 & 1 &  3 & 1 & 0 & 0 \\
1 & 1 & 0 & 1 & 0 &  0 & 0 & 1 & 1 \\
1 & 1 & 0 & 1 & 1 & -1 & 1 & 0 & 0 \\
1 & 1 & 1 & 0 & 0 &  1 & 0 & 1 & 1 \\
1 & 1 & 1 & 0 & 1 &  2 & 1 & 0 & 0 \\
1 & 1 & 1 & 1 & 0 &  1 & 0 & 1 & 1 \\
1 & 1 & 1 & 1 & 1 &  0 & 0 & 1 & 1 \\
\bottomrule
\end{tabular}
\footnotetext[1]{The arithmetic evaluation is $V = 2x - y + z$ where the intermediate variables for the Digit-Sum (DS) operation are defined as $x = a_i \oplus b_{i-1}$, $y = a_{i-1} \oplus b_{i-1}$, and $z = s_{i-1} \oplus b_{i-1}$. Note that through the bootstrapping $\text{LUT}_{\land}$ function, the mapped output $\text{DS}$ yields $1$ for values $\{-1, 2, 3\}$, and $0$ for values $\{0, 1\}$. Finally, the optimized sum is calculated as $\text{FA}^*_{\text{sum}} = b_i \oplus \text{DS}$.}
\end{table}

\subsection{Optimized Ciphertext-Plaintext Multiplication}
Ciphertext-ciphertext addition operations (e.g., ADD, ADDC) can be optimized by employing XOR3 and majority gates, which effectively reduces the computational cost of a full adder (FA) from $5$ to $2$ bootstrapping operations \cite{tasel2025improved}. When this optimization is applied to the intermediate addition stages within the Ct-Pt multiplication described in Section \ref{sec:mul}, the worst-case bootstrapping cost for an $\ell$-bit FULLMUL—which requires $\ell-1$ distinct $\ell$-bit additions—is reduced to $2\ell(\ell-1) = 2\ell^2 - 2\ell$. For the $\ell$-bit MUL variant, where the constituent ADDNC operations require $2\ell-1$ bootstrappings \cite{tasel2025improved}, this optimized overhead corresponds to the cumulative cost of performing ADDNC operations of decreasing lengths, ranging from $\ell-1$ bits down to $1$ bit. This evaluates exactly to $(\ell-1)^2$ bootstrapping operations.

Furthermore, because this optimization strategy is equally applicable to subtraction operations, it can be seamlessly integrated into the fast multiplication variants (i.e., $\text{FULLMUL\_FAST}$ and $\text{MUL\_FAST}$ described in Section \ref{sec:fastmul}). The overall performance and computational savings of all these optimized multiplication variants are discussed in Section \ref{sec:results}.

\subsection{Optimized Ciphertext-Plaintext Division}
The division method described in Section \ref{sec:div} involves iteratively applied shift, comparison, masking, and subtraction stages. In the variant where a ciphertext dividend is divided by a plaintext divisor, the $\ell$-bit comparison operation within these iterations is already highly simplified using standard 2-input logic gates. Consequently, a more optimized implementation utilizing unconventional logic components with three or more inputs remains unknown. However, much like addition, the $\ell$-bit subtract-without-carry (SUBNC) operation can be optimized to require only $2\ell - 1$ bootstrappings \cite{tasel2025improved}. Thus, recalculating the overall computational overhead yields a new upper bound of $3\ell^2 - 2\ell$ bootstrapping operations for the division process. As in the standard approach, because the bits within the associated registers gradually transition into ciphertexts over the course of the iterations, the actual computational cost typically falls slightly below this theoretical bound (see Section \ref{sec:results}).

Conversely, when the dividend is a plaintext and the divisor is a ciphertext, the computational cost escalates because the comparison transforms into a pure Ct-Ct evaluation. Nevertheless, this Ct-Ct comparison can be significantly optimized by employing a cascaded majority gate circuit, which reduces the cost of comparing two $\ell$-bit integers to exactly $\ell$ bootstrapping operations \cite{tasel2025improved}. Taking these optimized component costs into consideration, the overall bootstrapping requirement is substantially reduced, dropping from a previous upper bound of $10\ell^2 - 9\ell$ to $4\ell^2 - \ell$.

\section{Extended Ciphertext-Ciphertext Operations}
\label{sec:extendedctct}
In our previous work \cite{tasel2025improved}, we investigated the bootstrapping requirements of pure Ct-Ct arithmetic (addition, subtraction, and multiplication) and comparison operations, exploring their optimization through the use of unconventional logic gates specifically tailored for efficient execution within the Fully Homomorphic Encryption (FHE) framework. In this section, we address the previously unexplored operations of ciphertext negation, division, and introduce optimized implementations for multiplexers and conditional swap operations, which are highly advantageous for accelerating diverse algorithmic structures.

\subsection{Negation}
In our previous work \cite{tasel2025improved}, the computational cost of implementing negation (NEG) using standard 2-input gates was reported as $2\ell-3$ bootstrapping operations. This overhead can be formally verified through the add-without-carry (ADDNC) operation detailed in Section \ref{sec:addsub}. To negate an $\ell$-bit ciphertext $\mathbf{a}$, a two's complement operation is performed, which can be mathematically expressed as $\overline{\mathbf{a}} + 1$. This formulation inherently corresponds to a Ct-Pt addition. Considering that the evaluation of the final carry-out bit generated by the most significant bit (MSB) is unnecessary, the bootstrapping cost is validated by the equation $2(\ell - 1 - \min(\{i \mid b_i = 1\})) - 1 = 2\ell - 3$. In this context, the plaintext operand is $\mathbf{b} = 1$, which trivially yields $\min(\{i \mid b_i = 1\}) = 0$.

Conversely, by applying the optimization strategies for the ADDNC operation introduced in Section \ref{sec:optaddsub}, the total bootstrapping requirement for negation is substantially reduced to $\ell - 1 - \min(\{i \mid b_i = 1\}) = \ell - 1$.

\subsection{Division}
We implemented the division method detailed in Section \ref{sec:div} for the scenario where both the dividend and the divisor are ciphertexts, employing both standard 2-input gates and 3-input gates. It is important to note that in the standard approach, the sub-stages of the division process—namely comparison, masking, and subtraction—cannot fully benefit from the structural simplifications inherent to plaintext arithmetic, as this variant strictly evaluates Ct-Ct operations. Specifically, for $\ell$-bit integers, each iteration requires $4\ell - 3$ bootstrapping operations for comparison, $\ell$ for masking, and $5\ell - 6$ for subtraction. Consequently, the total computational overhead evaluates to an upper bound of $10\ell^2 - 9\ell$ bootstrapping operations, analogous to the plaintext-dividend/ciphertext-divisor scenario. However, because the remainder register $\mathbf{r}$ is initialized to zero, the actual computational cost in practice falls slightly below this theoretical upper bound.

By substituting the sub-components within the division algorithm with their optimized counterparts \cite{tasel2025improved}, the bootstrapping costs for the comparison and subtraction operations are significantly reduced to $\ell$ and $2\ell - 1$, respectively. Incorporating the $\ell$ bootstrapping cost of the masking operation per iteration, the revised upper bound for the total computational cost across all iterations evaluates to $4\ell^2 - \ell$.

\subsection{Multiplexer}
Multiplexers play a crucial role in decision-making and branching processes, effectively functioning as conditional operators in high-level programming architectures. A bitwise 2-to-1 multiplexer, which selects between two discrete states based on a selection bit $s$, can be straightforwardly formulated using standard 2-input logic gates as $\text{MUX}(s, a, b) = (\overline{s} \land a) \lor (s \land b)$. This conventional formulation necessitates three distinct logical gates, thereby incurring a computational cost of exactly three bootstrapping operations per evaluation.

Given the ubiquitous utility of multiplexers in algorithmic design, mitigating their associated bootstrapping overhead is of paramount importance. By leveraging homomorphic arithmetic evaluations, we can optimize this computational cost as follows:
\[
\text{MUX}^*(s, a, b) = f_{\text{bs}}(s + 2(s \lor a) - b, \text{LUT}_{\lor})
\]

This optimized procedure reduces the requirement to two bootstrapping operations in total: the first evaluates the logical OR between $s$ and $a$ utilizing a standard 2-input OR gate, while the second applies the bootstrapping function to map the resulting homomorphic arithmetic sum through an OR lookup table ($\text{LUT}_{\lor}$). The corresponding truth table for this optimized multiplexer evaluation is detailed in Table \ref{tab:mux_comparison}.

\begin{table}[h!]
\centering
\caption{Truth table comparing the standard multiplexer ($\text{MUX}$) and the optimized multiplexer ($\text{MUX}^*$).}
\label{tab:mux_comparison}
\begin{tabular}{ccccccc}
\toprule
$s$ & $a$ & $b$ & $s \lor a$ & $X$\footnotemark[1] & $\text{MUX}(s, a, b)$ & $\text{MUX}^*(s, a, b)$ \\ 
\midrule
0 & 0 & 0 & 0 &  0 & 0 & 0 \\
0 & 0 & 1 & 0 & -1 & 0 & 0 \\
0 & 1 & 0 & 1 &  2 & 1 & 1 \\
0 & 1 & 1 & 1 &  1 & 1 & 1 \\
1 & 0 & 0 & 1 &  3 & 0 & 0 \\
1 & 0 & 1 & 1 &  2 & 1 & 1 \\
1 & 1 & 0 & 1 &  3 & 0 & 0 \\
1 & 1 & 1 & 1 &  2 & 1 & 1 \\
\bottomrule
\end{tabular}
\footnotetext[1]{The intermediate arithmetic evaluation is denoted as $X = s + 2(s \lor a) - b$. Note that within the $p=4$ plaintext space, values $\{-1, 0, 3\}$ map to $0$, and $\{1, 2\}$ map to $1$ through the $\text{LUT}_{\lor}$ function.}
\end{table}

\subsection{Conditional Swap}
The conditional swap operation, denoted as $\text{SwapIf}$, is another fundamental computational primitive, particularly in privacy-preserving computation. It plays a central role in oblivious sorting algorithms, such as bitonic sorting networks, where data-independent comparison-and-swap operations enable sorting over encrypted values without revealing their order. Conditional swaps can also serve as building blocks in certain Oblivious RAM (ORAM) constructions and in constant-time cryptographic implementations, where they help avoid secret-dependent control flow. In the FHE setting, conditional swaps can be evaluated homomorphically, allowing the selection and exchange of encrypted values without decrypting the condition or the operands. Fundamentally, this operation can be defined using multiplexers to select between two discrete states based on a condition bit $c$:
\[
(x', y') = \text{SwapIf}(c, x, y) = (\text{MUX}(c, x, y), \text{MUX}(\overline{c}, x, y)).
\]
Using the standard $\text{MUX}$ implementation, this straightforward formulation necessitates six bootstrapping operations. Substituting the standard $\text{MUX}$ with our optimized $\text{MUX}^*$ reduces this computational overhead to four bootstrappings. Alternatively, this logic can be simplified strictly using standard Boolean gates:
\[
(x', y') = \text{SwapIf}(c, x, y) = (x \oplus m, y \oplus m) \quad \text{where} \quad m = c \land (x \oplus y).
\]
This standard gate-level simplification involves exactly four distinct logical operations, thereby intrinsically incurring a cost of four bootstrappings within TFHE environment.

Nevertheless, a further optimized variant tailored for the TFHE scheme can be constructed by leveraging 3-input logic gates. We formulate this optimized conditional swap, $\text{SwapIf}^*$, as follows:
\[
(x', y') = \text{SwapIf}^*(c, x, y) = (\text{MUX}^*(c, x, y), \text{XOR3}(x', x, y)).
\]

The correctness of this formulation is straightforward to formally verify. The first output, $x'$, assumes the value of either $x$ or $y$ depending on the multiplexer condition $c$. For the second output, if no swap occurs (i.e., $x' = x$), the expression evaluates to $\text{XOR3}(x, x, y) = x \oplus x \oplus y = y$. Conversely, if a swap is executed (i.e., $x' = y$), it evaluates to $\text{XOR3}(y, x, y) = y \oplus x \oplus y = x$. 

As established previously, the optimized $\text{MUX}^*$ requires two bootstrapping operations. Furthermore, the $\text{XOR3}$ gate can be evaluated with a single bootstrapping operation while maintaining strict compatibility with the same plaintext space ($p=4$). Consequently, this novel $\text{SwapIf}^*$ construct successfully reduces the total computational cost of a conditional swap to merely three bootstrapping operations.

\section{Results and Discussion}\label{sec:results}
All experimental evaluations were carried out on a Linux workstation equipped with an Intel\textsuperscript{\textregistered} Core\textsuperscript{\texttrademark} i9-10900KF processor operating at 3.70 GHz and 64 GB of system memory. The proposed algorithms were implemented using the C++17 standard alongside the OpenFHE library (version 1.5.0), and the codebase was compiled using GCC g++ 13. To ensure reproducibility, the complete source code associated with this research has been open-sourced and is accessible via GitHub\footnote{The source code is available at: \url{https://github.com/fstasel/compute-fhe}}. 

Regarding the cryptographic backend, OpenFHE relies on the DM scheme \cite{ducas2015}, enhanced by the bootstrapping optimizations detailed in \cite{micciancio2021bootstrapping}. The library provides predefined parameter profiles—namely \texttt{STD128}, \texttt{STD192}, and \texttt{STD256}—which are derived directly from the Homomorphic Encryption Security Standard guidelines \cite{cryptoeprint:2019/939} to guarantee estimated security levels of 128, 192, and 256 bits, respectively. For our benchmarks, we comprehensively evaluated our implementations across all of these security levels using the GINX bootstrapping technique. Furthermore, to accommodate the evaluation of our 3-input logic gates, we leveraged the library's specialized parameter configurations that provide an increased noise budget. These enhanced profiles are denoted by the \texttt{\_3} suffix (e.g., \texttt{STD128\_3}, \texttt{STD192\_3}, and \texttt{STD256\_3}), ensuring robust ciphertext integrity during the execution of operations with higher input counts.

\subsection{Bootstrapping and Time Performance Analysis}
Table \ref{tab:bs_times} presents the average execution times and standard deviations for $10,000$ bootstrapping operations across various security levels. As expected, the bootstrapping latency increases in tandem with the security level. Furthermore, the \texttt{\_3} parameter variants designed to accommodate 3-input gate evaluations exhibit a noticeably higher computational load compared to the standard profiles tailored for 2-input gates.

\begin{table}[h!]
\centering
\caption{Average execution time and standard deviation for $10,000$ bootstrapping operations across different OpenFHE parameter profiles.}
\label{tab:bs_times}
\begin{tabular}{lcc}
\toprule
\textbf{Parameter Profile} & \textbf{Avg. BS Time (ms)} & \textbf{Std. Dev. (ms)} \\
\midrule
\texttt{STD128}   & 72  & 0.6 \\
\texttt{STD128\_3} & 112 & 1.0 \\
\texttt{STD192}   & 155 & 0.5 \\
\texttt{STD192\_3} & 172 & 0.6 \\
\texttt{STD256}   & 304 & 1.0 \\
\texttt{STD256\_3} & 427 & 1.5 \\
\bottomrule
\end{tabular}
\end{table}

\begin{table}[h!]
\centering
\caption{Maximum and average bootstrapping counts (BS\#) for Ciphertext-Plaintext (Ct-Pt) operations across standard and optimized implementations.}
\label{tab:ctpt_operations}
\begin{tabular}{lcccccc}
\toprule
\multirow{2}{*}{\textbf{Ct-Pt Operation}} & \multirow{2}{*}{\textbf{Bit Size}} & \multicolumn{2}{c}{\textbf{Standard}} & \multicolumn{2}{c}{\textbf{Optimized}} & \multirow{2}{*}{\textbf{Gain}} \\
\cmidrule(lr){3-4} \cmidrule(lr){5-6}
 & & \textbf{BS\# Max} & \textbf{BS\# Avg} & \textbf{BS\# Max} & \textbf{BS\# Avg} & \\
\midrule
\multirow{4}{*}{ADDNC/SUBNC} 
 & 4  & 5 & 3 & \textbf{3} & \textbf{2} & 1.67x \\
 & 8  & 13 & 11 & \textbf{7} & \textbf{6} & 1.86x \\
 & 16 & 29 & 27 & \textbf{15} & \textbf{14} & 1.93x \\
 & 32 & 61 & 59 & \textbf{31} & \textbf{30} & 1.97x \\
\midrule
\multirow{4}{*}{CLTE/CGT} 
 & 4  & 3 & 2 & 3 & 2 & - \\
 & 8  & 7 & 6 & 7 & 6 & - \\
 & 16 & 15 & 14 & 15 & 14 & - \\
 & 32 & 31 & 30 & 31 & 30 & - \\
\midrule
\multirow{4}{*}{CEQ/CNEQ} 
 & 4  & 3 & 3 & 3 & 3 & - \\
 & 8  & 7 & 7 & 7 & 7 & - \\
 & 16 & 15 & 15 & 15 & 15 & - \\
 & 32 & 31 & 31 & 31 & 31 & - \\
\midrule
\multirow{4}{*}{FULLMUL} 
 & 4  & 48 & 15 & \textbf{24} & \textbf{8} & 2.00x \\
 & 8  & 256 & 102 & \textbf{112} & \textbf{48} & 2.29x \\
 & 16 & 1152 & 518 & \textbf{480} & \textbf{223} & 2.40x \\
 & 32 & 4864 & 2310 & \textbf{1984} & \textbf{957} & 2.45x \\
\midrule
\multirow{4}{*}{FULLMUL\_FAST} 
 & 4  & 31 & 12 & \textbf{16} & \textbf{7} & 1.94x \\
 & 8  & 145 & 84 & \textbf{64} & \textbf{40} & 2.27x \\
 & 16 & 613 & 444 & \textbf{256} & \textbf{194} & 2.39x \\
 & 32 & 2503 & 2059 & \textbf{1024} & \textbf{858} & 2.44x \\
\midrule
\multirow{4}{*}{MUL} 
 & 4  & 14 & 4 & \textbf{9} & \textbf{3} & 1.56x \\
 & 8  & 100 & 38 & \textbf{49} & \textbf{19} & 2.04x \\
 & 16 & 512 & 224 & \textbf{225} & \textbf{99} & 2.28x \\
 & 32 & 2296 & 1076 & \textbf{961} & \textbf{451} & 2.39x \\
\midrule
\multirow{4}{*}{MUL\_FAST} 
 & 4  & 9 & 3 & \textbf{6} & \textbf{2} & 1.50x \\
 & 8  & 56 & 29 & \textbf{28} & \textbf{15} & 2.00x \\
 & 16 & 270 & 181 & \textbf{120} & \textbf{81} & 2.25x \\
 & 32 & 1178 & 921 & \textbf{496} & \textbf{389} & 2.38x \\
\midrule
\multirow{4}{*}{BOOTHSMUL} 
 & 4  & 76 & 38 & \textbf{36} & \textbf{18} & 2.11x \\
 & 8  & 312 & 156 & \textbf{136} & \textbf{68} & 2.29x \\
 & 16 & 1264 & 632 & \textbf{528} & \textbf{264} & 2.39x \\
 & 32 & 5088 & 2544 & \textbf{2080} & \textbf{1040} & 2.45x \\
\midrule
\multirow{4}{*}{DIV (Ct/Pt)} 
 & 4  & 34 & 16 & \textbf{28} & \textbf{12} & 1.33x \\
 & 8  & 158 & 61 & \textbf{152} & \textbf{47} & 1.30x \\
 & 16 & 694 & 201 & \textbf{688} & \textbf{163} & 1.23x \\
 & 32 & 2438 & 673 & \textbf{2216} & \textbf{587} & 1.15x \\
\midrule
\multirow{4}{*}{DIV (Pt/Ct)} 
 & 4  & 96 & 89 & \textbf{48} & \textbf{47} & 2.00x \\
 & 8  & 504 & 489 & \textbf{224} & \textbf{223} & 2.25x \\
 & 16 & 2280 & 2249 & \textbf{960} & \textbf{959} & 2.38x \\
 & 32 & 9672 & 9609 & \textbf{3968} & \textbf{3967} & 2.44x \\
\bottomrule
\end{tabular}
\end{table}

Table \ref{tab:ctpt_operations} presents a comparative analysis of the maximum and average bootstrapping counts required by various arithmetic and comparison operators for different bit lengths in ciphertext-plaintext (Ct-Pt) evaluations. In this context, the average count denotes the expected number of bootstrappings when evaluating against a uniformly selected random plaintext. The table contrasts the conventional implementation utilizing standard 2-input logic gates (as detailed in Section \ref{sec:ctpt_arithmetic_2input}) with our proposed optimized implementation, which leverages FHE-friendly 3-input logic gates (introduced in Section \ref{sec:opt_ctpt}). To facilitate a comprehensive evaluation of the multiplication algorithms, the well-known Booth's multiplication (BOOTHSMUL) algorithm \cite{stallings2010computer} is included in the benchmarks. Additionally, two variants of the division operation are evaluated: ciphertext dividend by a plaintext divisor (DIV (Ct/Pt)) and plaintext dividend by a ciphertext divisor (DIV (Pt/Ct)).

As demonstrated in the table, the optimized implementation yields significant performance gains by reducing the bootstrapping overhead across all arithmetic operations, achieving overall reduction factors of up to 2.45$\times$. Conversely, the bootstrapping requirements for the comparison operators (CEQ, CNEQ, CLTE, and CGT) remain unchanged since the standard 2-input gate implementations for these specific operations are already highly streamlined at the logical level, and a more optimized variant has not yet been derived. Nevertheless, the proposed optimizations successfully achieve maximum performance gains of up to 1.97$\times$ for addition operations and up to 2.45$\times$ for multiplication operations.

When comparing specific multiplication approaches, the FULLMUL\_FAST and MUL\_FAST variants consistently outperform their standard FULLMUL and MUL counterparts across all bit sizes. In contrast, the direct implementation of Booth's algorithm imposes a substantially heavier bootstrapping requirement. However, a crucial distinction must be emphasized regarding their applicability: Booth's algorithm inherently performs full multiplication on signed integers, whereas the FULLMUL variants operate exclusively on unsigned integers. On the other hand, while the MUL and MUL\_FAST operations truncate the final product to $l$-bits---which may initially appear as a limitation---they possess the distinct advantage of seamlessly supporting signed integers, provided that overflow conditions are properly managed. Furthermore, these MUL variants can easily accomplish full signed multiplication by sufficiently increasing the operational bit size and applying simple sign-extension to the inputs.

As anticipated, division operations (DIV) incur a considerably higher computational cost compared to multiplication. Interestingly, however, when the divisor is a plaintext (i.e., DIV (Ct/Pt)), the operation actually requires fewer bootstrapping operations than Booth's full multiplication algorithm. Despite this specific efficiency, it remains evident that homomorphic division algorithms demand further structural optimization. Consequently, algorithmic designs in TFHE should strive to avoid or minimize the use of division and modulo operations wherever feasible.

\begin{table}[h!]
\centering
\caption{Bootstrapping counts (BS\#) for Ciphertext-Ciphertext (Ct-Ct) operations across standard and optimized implementations.}
\label{tab:ctct_operations}
\begin{tabular}{lcccc}
\toprule
\textbf{Ct-Ct Operation} & \textbf{Bit Size} & \textbf{Standard BS\#} & \textbf{Optimized BS\#} & \textbf{Gain} \\
\midrule
MUX & 1 & 3 & \textbf{2} & 1.50x \\
\midrule
DS & 1 & 2 & \textbf{1} & 2.00x \\
\midrule
SwapIf & 1 & 4 & \textbf{3} & 1.33x \\
\midrule
\multirow{4}{*}{NEG} 
 & 4  & 5 & \textbf{3} & 1.67x \\
 & 8  & 13 & \textbf{7} & 1.86x \\
 & 16 & 29 & \textbf{15} & 1.93x \\
 & 32 & 61 & \textbf{31} & 1.97x \\
\midrule
\multirow{4}{*}{DIV} 
 & 4  & 108 & \textbf{60} & 1.80x \\
 & 8  & 528 & \textbf{248} & 2.13x \\
 & 16 & 2328 & \textbf{1008} & 2.31x \\
 & 32 & 9768 & \textbf{4064} & 2.40x \\
\bottomrule
\end{tabular}
\end{table}

Table \ref{tab:ctct_operations} presents a comprehensive comparison between implementations using standard logic gates and our proposed optimized approach for the ciphertext-ciphertext (Ct-Ct) arithmetic operations detailed in Sections \ref{sec:extendedctct} and \ref{sec:optaddsub}. This evaluation also incorporates the DS operation, which serves as the core computational primitive for the optimized Ct-Pt addition and subtraction algorithms. As demonstrated in the table, the optimized methodology yields a substantial reduction in bootstrapping overhead across all evaluated operations. Our experimental results indicate that these optimizations translate to significant computational gains, achieving reduction factors of up to 2.40$\times$.

\begin{table}[h!]
\centering
\caption{Estimated execution times (in seconds) for Ct-Pt and Ct-Ct operations across different security levels.}
\label{tab:execution_times}
\setlength{\tabcolsep}{2pt}
\tiny
\begin{tabular}{l l ccc ccc ccc}
\toprule
\multirow{3}{*}{\textbf{Op.}} & \multirow{3}{*}{\textbf{Bits}} & \multicolumn{3}{c}{\textbf{128-bit (s)}} & \multicolumn{3}{c}{\textbf{192-bit (s)}} & \multicolumn{3}{c}{\textbf{256-bit (s)}} \\
\cmidrule(lr){3-5} \cmidrule(lr){6-8} \cmidrule(lr){9-11}
 & & \multicolumn{1}{c}{\textbf{Standard}} & \multicolumn{1}{c}{\textbf{Optimized}} & \multirow{2}{*}{\textbf{Spd}} & \multicolumn{1}{c}{\textbf{Standard}} & \multicolumn{1}{c}{\textbf{Optimized}} & \multirow{2}{*}{\textbf{Spd}} & \multicolumn{1}{c}{\textbf{Standard}} & \multicolumn{1}{c}{\textbf{Optimized}} & \multirow{2}{*}{\textbf{Spd}} \\
\cmidrule(lr){3-4} \cmidrule(lr){6-7} \cmidrule(lr){9-10}
 & & \multicolumn{1}{c}{\textbf{Max./Avg.}} & \multicolumn{1}{c}{\textbf{Max./Avg.}} & & \multicolumn{1}{c}{\textbf{Max./Avg.}} & \multicolumn{1}{c}{\textbf{Max./Avg.}} & & \multicolumn{1}{c}{\textbf{Max./Avg.}} & \multicolumn{1}{c}{\textbf{Max./Avg.}} & \\
\midrule
\multicolumn{11}{c}{\textbf{Ciphertext-Plaintext (Ct-Pt) Operations}} \\
\midrule
\multirow{4}{*}{\begin{tabular}{@{}l@{}}ADDNC \\ SUBNC\end{tabular}}
  & 4 & 0.36 / \textbf{0.22} & \textbf{0.34} / 0.22 & 1.07x & 0.78 / 0.47 & \textbf{0.52} / \textbf{0.34} & 1.50x & 1.52 / 0.91 & \textbf{1.28} / \textbf{0.85} & 1.19x \\
  & 8 & 0.94 / 0.79 & \textbf{0.78} / \textbf{0.67} & 1.19x & 2.02 / 1.71 & \textbf{1.20} / \textbf{1.03} & 1.67x & 3.95 / 3.34 & \textbf{2.99} / \textbf{2.56} & 1.32x \\
  & 16 & 2.09 / 1.94 & \textbf{1.68} / \textbf{1.57} & 1.24x & 4.50 / 4.18 & \textbf{2.58} / \textbf{2.41} & 1.74x & 8.82 / 8.21 & \textbf{6.41} / \textbf{5.98} & 1.38x \\
  & 32 & 4.39 / 4.25 & \textbf{3.47} / \textbf{3.36} & 1.26x & 9.46 / 9.14 & \textbf{5.33} / \textbf{5.16} & 1.77x & 18.5 / 17.9 & \textbf{13.2} / \textbf{12.8} & 1.40x \\
\midrule
\multirow{4}{*}{\begin{tabular}{@{}l@{}}CLTE \\ CGT\end{tabular}}
  & 4 & \textbf{0.22} / \textbf{0.14} & 0.34 / 0.22 & \multicolumn{1}{c}{-} & \textbf{0.47} / \textbf{0.31} & 0.52 / 0.34 & \multicolumn{1}{c}{-} & \textbf{0.91} / \textbf{0.61} & 1.28 / 0.85 & \multicolumn{1}{c}{-} \\
  & 8 & \textbf{0.50} / \textbf{0.43} & 0.78 / 0.67 & \multicolumn{1}{c}{-} & \textbf{1.08} / \textbf{0.93} & 1.20 / 1.03 & \multicolumn{1}{c}{-} & \textbf{2.13} / \textbf{1.82} & 2.99 / 2.56 & \multicolumn{1}{c}{-} \\
  & 16 & \textbf{1.08} / \textbf{1.01} & 1.68 / 1.57 & \multicolumn{1}{c}{-} & \textbf{2.33} / \textbf{2.17} & 2.58 / 2.41 & \multicolumn{1}{c}{-} & \textbf{4.56} / \textbf{4.26} & 6.41 / 5.98 & \multicolumn{1}{c}{-} \\
  & 32 & \textbf{2.23} / \textbf{2.16} & 3.47 / 3.36 & \multicolumn{1}{c}{-} & \textbf{4.80} / \textbf{4.65} & 5.33 / 5.16 & \multicolumn{1}{c}{-} & \textbf{9.42} / \textbf{9.12} & 13.2 / 12.8 & \multicolumn{1}{c}{-} \\
\midrule
\multirow{4}{*}{\begin{tabular}{@{}l@{}}CEQ \\ CNEQ\end{tabular}}
  & 4 & \textbf{0.22} / \textbf{0.22} & 0.34 / 0.34 & \multicolumn{1}{c}{-} & \textbf{0.47} / \textbf{0.47} & 0.52 / 0.52 & \multicolumn{1}{c}{-} & \textbf{0.91} / \textbf{0.91} & 1.28 / 1.28 & \multicolumn{1}{c}{-} \\
  & 8 & \textbf{0.50} / \textbf{0.50} & 0.78 / 0.78 & \multicolumn{1}{c}{-} & \textbf{1.08} / \textbf{1.08} & 1.20 / 1.20 & \multicolumn{1}{c}{-} & \textbf{2.13} / \textbf{2.13} & 2.99 / 2.99 & \multicolumn{1}{c}{-} \\
  & 16 & \textbf{1.08} / \textbf{1.08} & 1.68 / 1.68 & \multicolumn{1}{c}{-} & \textbf{2.33} / \textbf{2.33} & 2.58 / 2.58 & \multicolumn{1}{c}{-} & \textbf{4.56} / \textbf{4.56} & 6.41 / 6.41 & \multicolumn{1}{c}{-} \\
  & 32 & \textbf{2.23} / \textbf{2.23} & 3.47 / 3.47 & \multicolumn{1}{c}{-} & \textbf{4.80} / \textbf{4.80} & 5.33 / 5.33 & \multicolumn{1}{c}{-} & \textbf{9.42} / \textbf{9.42} & 13.2 / 13.2 & \multicolumn{1}{c}{-} \\
\midrule
\multirow{4}{*}{F.MUL}
  & 4 & 3.46 / 1.08 & \textbf{2.69} / \textbf{0.90} & 1.29x & 7.44 / 2.33 & \textbf{4.13} / \textbf{1.38} & 1.80x & 14.6 / 4.56 & \textbf{10.2} / \textbf{3.42} & 1.42x \\
  & 8 & 18.4 / 7.34 & \textbf{12.5} / \textbf{5.38} & 1.47x & 39.7 / 15.8 & \textbf{19.3} / \textbf{8.26} & 2.06x & 77.8 / 31.0 & \textbf{47.8} / \textbf{20.5} & 1.63x \\
  & 16 & 82.9 / 37.3 & \textbf{53.8} / \textbf{25.0} & 1.54x & 179 / 80.3 & \textbf{82.6} / \textbf{38.4} & 2.16x & 350 / 157 & \textbf{205} / \textbf{95.2} & 1.71x \\
  & 32 & 350 / 166 & \textbf{222} / \textbf{107} & 1.58x & 754 / 358 & \textbf{341} / \textbf{165} & 2.21x & 1,479 / 702 & \textbf{847} / \textbf{409} & 1.75x \\
\midrule
\multirow{4}{*}{\begin{tabular}{@{}l@{}}F.MUL \\ FAST\end{tabular}}
  & 4 & 2.23 / 0.86 & \textbf{1.79} / \textbf{0.78} & 1.25x & 4.80 / 1.86 & \textbf{2.75} / \textbf{1.20} & 1.75x & 9.42 / 3.65 & \textbf{6.83} / \textbf{2.99} & 1.38x \\
  & 8 & 10.4 / 6.05 & \textbf{7.17} / \textbf{4.48} & 1.46x & 22.5 / 13.0 & \textbf{11.0} / \textbf{6.88} & 2.04x & 44.1 / 25.5 & \textbf{27.3} / \textbf{17.1} & 1.61x \\
  & 16 & 44.1 / 32.0 & \textbf{28.7} / \textbf{21.7} & 1.54x & 95.0 / 68.8 & \textbf{44.0} / \textbf{33.4} & 2.16x & 186 / 135 & \textbf{109} / \textbf{82.8} & 1.70x \\
  & 32 & 180 / 148 & \textbf{115} / \textbf{96.1} & 1.57x & 388 / 319 & \textbf{176} / \textbf{148} & 2.20x & 761 / 626 & \textbf{437} / \textbf{366} & 1.74x \\
\midrule
\multirow{4}{*}{MUL}
  & 4 & 1.01 / \textbf{0.29} & 1.01 / 0.34 & \multicolumn{1}{c}{-} & 2.17 / 0.62 & \textbf{1.55} / \textbf{0.52} & 1.40x & 4.26 / \textbf{1.22} & \textbf{3.84} / 1.28 & 1.11x \\
  & 8 & 7.20 / 2.74 & \textbf{5.49} / \textbf{2.13} & 1.31x & 15.5 / 5.89 & \textbf{8.43} / \textbf{3.27} & 1.84x & 30.4 / 11.6 & \textbf{20.9} / \textbf{8.11} & 1.45x \\
  & 16 & 36.9 / 16.1 & \textbf{25.2} / \textbf{11.1} & 1.46x & 79.4 / 34.7 & \textbf{38.7} / \textbf{17.0} & 2.05x & 156 / 68.1 & \textbf{96.1} / \textbf{42.3} & 1.62x \\
  & 32 & 165 / 77.5 & \textbf{108} / \textbf{50.5} & 1.54x & 356 / 167 & \textbf{165} / \textbf{77.6} & 2.15x & 698 / 327 & \textbf{410} / \textbf{193} & 1.70x \\
\midrule
\multirow{4}{*}{\begin{tabular}{@{}l@{}}MUL \\ FAST\end{tabular}}
  & 4 & \textbf{0.65} / \textbf{0.22} & 0.67 / 0.22 & \multicolumn{1}{c}{-} & 1.40 / 0.47 & \textbf{1.03} / \textbf{0.34} & 1.35x & 2.74 / 0.91 & \textbf{2.56} / \textbf{0.85} & 1.07x \\
  & 8 & 4.03 / 2.09 & \textbf{3.14} / \textbf{1.68} & 1.29x & 8.68 / 4.50 & \textbf{4.82} / \textbf{2.58} & 1.80x & 17.0 / 8.82 & \textbf{12.0} / \textbf{6.41} & 1.42x \\
  & 16 & 19.4 / 13.0 & \textbf{13.4} / \textbf{9.07} & 1.45x & 41.9 / 28.1 & \textbf{20.6} / \textbf{13.9} & 2.03x & 82.1 / 55.0 & \textbf{51.2} / \textbf{34.6} & 1.60x \\
  & 32 & 84.8 / 66.3 & \textbf{55.6} / \textbf{43.6} & 1.53x & 183 / 143 & \textbf{85.3} / \textbf{66.9} & 2.14x & 358 / 280 & \textbf{212} / \textbf{166} & 1.69x \\
\midrule
\multirow{4}{*}{BOOTHS.}
  & 4 & 5.47 / 2.74 & \textbf{4.03} / \textbf{2.02} & 1.36x & 11.8 / 5.89 & \textbf{6.19} / \textbf{3.10} & 1.90x & 23.1 / 11.6 & \textbf{15.4} / \textbf{7.69} & 1.50x \\
  & 8 & 22.5 / 11.2 & \textbf{15.2} / \textbf{7.62} & 1.47x & 48.4 / 24.2 & \textbf{23.4} / \textbf{11.7} & 2.07x & 94.8 / 47.4 & \textbf{58.1} / \textbf{29.0} & 1.63x \\
  & 16 & 91.0 / 45.5 & \textbf{59.1} / \textbf{29.6} & 1.54x & 196 / 98.0 & \textbf{90.8} / \textbf{45.4} & 2.16x & 384 / 192 & \textbf{225} / \textbf{113} & 1.70x \\
  & 32 & 366 / 183 & \textbf{233} / \textbf{116} & 1.57x & 789 / 394 & \textbf{358} / \textbf{179} & 2.20x & 1,547 / 773 & \textbf{888} / \textbf{444} & 1.74x \\
\midrule
\multirow{4}{*}{\begin{tabular}{@{}l@{}}DIV \\ (Ct/Pt)\end{tabular}}
  & 4 & \textbf{2.45} / \textbf{1.15} & 3.14 / 1.34 & \multicolumn{1}{c}{-} & 5.27 / 2.48 & \textbf{4.82} / \textbf{2.06} & 1.20x & \textbf{10.3} / \textbf{4.86} & 12.0 / 5.12 & \multicolumn{1}{c}{-} \\
  & 8 & \textbf{11.4} / \textbf{4.39} & 17.0 / 5.26 & \multicolumn{1}{c}{-} & \textbf{24.5} / 9.46 & 26.1 / \textbf{8.08} & 1.17x & \textbf{48.0} / \textbf{18.5} & 64.9 / 20.1 & \multicolumn{1}{c}{-} \\
  & 16 & \textbf{50.0} / \textbf{14.5} & 77.1 / 18.3 & \multicolumn{1}{c}{-} & \textbf{108} / 31.2 & 118 / \textbf{28.0} & 1.11x & \textbf{211} / \textbf{61.1} & 294 / 69.6 & \multicolumn{1}{c}{-} \\
  & 32 & \textbf{176} / \textbf{48.5} & 248 / 65.7 & \multicolumn{1}{c}{-} & \textbf{378} / 104 & 381 / \textbf{101} & 1.03x & \textbf{741} / \textbf{205} & 946 / 251 & \multicolumn{1}{c}{-} \\
\midrule
\multirow{4}{*}{\begin{tabular}{@{}l@{}}DIV \\ (Pt/Ct)\end{tabular}}
  & 4 & 6.91 / 6.41 & \textbf{5.38} / \textbf{5.26} & 1.29x & 14.9 / 13.8 & \textbf{8.26} / \textbf{8.08} & 1.80x & 29.2 / 27.1 & \textbf{20.5} / \textbf{20.1} & 1.42x \\
  & 8 & 36.3 / 35.2 & \textbf{25.1} / \textbf{25.0} & 1.45x & 78.1 / 75.8 & \textbf{38.5} / \textbf{38.4} & 2.03x & 153 / 149 & \textbf{95.6} / \textbf{95.2} & 1.60x \\
  & 16 & 164 / 162 & \textbf{108} / \textbf{107} & 1.53x & 353 / 349 & \textbf{165} / \textbf{165} & 2.14x & 693 / 684 & \textbf{410} / \textbf{409} & 1.69x \\
  & 32 & 696 / 692 & \textbf{444} / \textbf{444} & 1.57x & 1,499 / 1,489 & \textbf{682} / \textbf{682} & 2.20x & 2,940 / 2,921 & \textbf{1,694} / \textbf{1,694} & 1.74x \\
\midrule
\multicolumn{11}{c}{\textbf{Ciphertext-Ciphertext (Ct-Ct) Operations}} \\
\midrule
MUX
 & 1 & \textbf{0.22} & 0.22 & \multicolumn{1}{c}{-} & 0.47 & \textbf{0.34} & 1.35x & 0.91 & \textbf{0.85} & 1.07x \\
\midrule
DS
 & 1 & 0.14 & \textbf{0.11} & 1.29x & 0.31 & \textbf{0.17} & 1.80x & 0.61 & \textbf{0.43} & 1.42x \\
\midrule
SwapIf
 & 1 & \textbf{0.29} & 0.34 & \multicolumn{1}{c}{-} & 0.62 & \textbf{0.52} & 1.20x & \textbf{1.22} & 1.28 & \multicolumn{1}{c}{-} \\
\midrule
\multirow{4}{*}{NEG}
  & 4 & 0.36 & \textbf{0.34} & 1.07x & 0.78 & \textbf{0.52} & 1.50x & 1.52 & \textbf{1.28} & 1.19x \\
  & 8 & 0.94 & \textbf{0.78} & 1.19x & 2.02 & \textbf{1.20} & 1.67x & 3.95 & \textbf{2.99} & 1.32x \\
  & 16 & 2.09 & \textbf{1.68} & 1.24x & 4.50 & \textbf{2.58} & 1.74x & 8.82 & \textbf{6.41} & 1.38x \\
  & 32 & 4.39 & \textbf{3.47} & 1.26x & 9.46 & \textbf{5.33} & 1.77x & 18.5 & \textbf{13.2} & 1.40x \\
\midrule
\multirow{4}{*}{DIV}
  & 4 & 7.78 & \textbf{6.72} & 1.16x & 16.7 & \textbf{10.3} & 1.62x & 32.8 & \textbf{25.6} & 1.28x \\
  & 8 & 38.0 & \textbf{27.8} & 1.37x & 81.8 & \textbf{42.7} & 1.92x & 161 & \textbf{106} & 1.52x \\
  & 16 & 168 & \textbf{113} & 1.48x & 361 & \textbf{173} & 2.08x & 708 & \textbf{430} & 1.64x \\
  & 32 & 703 & \textbf{455} & 1.55x & 1,514 & \textbf{699} & 2.17x & 2,969 & \textbf{1,735} & 1.71x \\
\bottomrule
\end{tabular}
\end{table}

The overall execution times for the arithmetic and comparison operations were estimated by multiplying the total number of required bootstrappings by the latency of a single bootstrapping operation. These estimations are detailed in Table \ref{tab:execution_times}. As shown in the table, the standard implementation, constructed with 2-input logic gates, relies on the default \texttt{STD128}, \texttt{STD192}, and \texttt{STD256} TFHE parameter sets provided by the OpenFHE library, which correspond to varying security levels. In contrast, because the optimized approach utilizes 3-input logic gates, it necessitates cryptosystem parameters that offer a higher noise budget. Consequently, the evaluations for the optimized approach employ the bootstrapping latencies associated with the \texttt{STD128\_3}, \texttt{STD192\_3}, and \texttt{STD256\_3} parameter profiles.

Given that the single-bootstrapping latency for these \texttt{\_3} variants is inherently higher than that of the standard profiles, realizing an effective speedup depends entirely on achieving a sufficiently large reduction in the total bootstrapping count. Estimating overall execution time by multiplying the single bootstrapping latency by the total bootstrapping count is a well-established and highly accurate methodology, as demonstrated in prior studies \cite{song2019bitwise, yu2023synthesis, tasel2025improved}. 

According to Table \ref{tab:execution_times}, the optimized approach significantly outperforms the standard implementation across most operations and parameter sets, yielding effective speedups of up to 2.20$\times$. However, for ciphertext-plaintext (Ct-Pt) comparison operations (CEQ, CNEQ, CLTE, and CGT), the number of required bootstrappings remains identical to the standard approach. Due to the increased single-bootstrapping latency of the \texttt{\_3} profiles, the optimized approach paradoxically demands more time for these specific operations. Additionally, for the DIV (Ct/Pt) and SwapIf operations at the 128-bit and 256-bit security levels, the minor reduction in the bootstrapping count is insufficient to offset the higher per-bootstrapping latency, resulting in no effective speedup. 

Nevertheless, it is crucial to emphasize that the overall performance of a comprehensive homomorphic algorithm depends entirely on the relative frequency and combination of these diverse operations within the computational circuit. Even if certain isolated operations do not exhibit a direct speedup, the substantial cumulative reduction in the total number of bootstrappings provided by the optimized approach will inevitably drive down the average execution time of complex, real-world FHE applications. Furthermore, the integration of hardware acceleration---such as OpenFHE's support for the Intel HEXL library---not only reduces the absolute bootstrapping latencies across the board, but also significantly narrows the performance gap between the standard (\texttt{STD*}) and the extended (\texttt{STD*\_3}) parameter sets \cite{tacsel2026computefhe}. This convergence further mitigates any latency penalties incurred by the 3-input gate optimizations.

\begin{table}[h!]
\centering
\caption{Comparison of the required gate counts (bootstrapping operations) for 64-bit arithmetic operations across state-of-the-art TFHE circuit synthesis frameworks and the approaches proposed in the present study and our prior work \cite{tasel2025improved}.}
\label{tab:sota_comparison}
\begin{tabular}{l rrrr rr}
\toprule
\multirow{3}{*}{\textbf{Operation}} & \multicolumn{4}{c}{\textbf{State-of-the-Art (SOTA) Frameworks}} & \multicolumn{2}{c}{\textbf{ComputeFHE (Ours)}} \\
\cmidrule(lr){2-5} \cmidrule(lr){6-7}
 & \textbf{FHEDA} & \textbf{Singh et al.} & \textbf{BOLT} & \textbf{FHEMIST} & \textbf{Ct-Ct} & \textbf{Ct-Pt (Max.)} \\
 & \cite{singh2024fheda} & \cite{singh2025efficient} & \cite{chaturvedi2026bolt} & \cite{singh2026fhemist} & & \\
\midrule
\textbf{Add64} & 312 & 251 & 256 & 250 & \textbf{127} & \textbf{63} \\
\textbf{Mul64} & 11,722 & 9,830 & 9,893 & 9,766 & \textbf{5,986} & \textbf{1,999} \\
\textbf{Sub64} & 375 & 314 & 323 & 313 & \textbf{127} & \textbf{63} \\
\textbf{Div64} & 21,984 & 17,581 & 17,667 & 17,395 & \textbf{16,320} & \begin{tabular}{@{}r@{}}Ct/Pt: \textbf{11,968} \\ Pt/Ct: \textbf{16,128}\end{tabular} \\
\textbf{Neg64} & 190 & 189 & 189 & 126 & \textbf{63} & \multicolumn{1}{c}{-} \\
\bottomrule
\end{tabular}
\end{table}

Table \ref{tab:sota_comparison} presents a comprehensive benchmarking of the required gate counts---which directly correspond to the number of costly bootstrapping operations---for fundamental 64-bit arithmetic circuits across several state-of-the-art (SOTA) TFHE optimization frameworks. The baseline methodologies include FHEDA \cite{singh2024fheda}, the convex sub-graph optimization technique proposed by Singh et al. \cite{singh2025efficient}, BOLT \cite{chaturvedi2026bolt}, and FHEMIST \cite{singh2026fhemist}. 

As demonstrated in the results, our proposed ComputeFHE framework achieves drastic reductions in bootstrapping counts across all evaluated operations compared to existing literature. While prior studies heavily rely on generic logic resynthesis, maximum independent set heuristics, and standard technology mapping to minimize bootstrapping bottlenecks \cite{chaturvedi2026bolt, singh2026fhemist}, they remain fundamentally constrained by traditional 2-input gate representations. In contrast, by exploiting optimized gate configurations and dedicated execution profiles, ComputeFHE successfully bypasses these generic synthesis limitations. 

\begin{table}[h!]
\centering
\caption{Comparison of the required gate counts (bootstrapping operations) for composite arithmetic benchmarks between the gate-level synthesis of HELM \cite{gouert2025helm} and the approaches proposed in the present study and our prior work \cite{tasel2025improved}.}
\label{tab:helm_comparison}
\begin{tabular}{l c r rr}
\toprule
\multirow{2}{*}{\textbf{Benchmark}} & \multirow{2}{*}{\textbf{Bit Size}} & \textbf{HELM \cite{gouert2025helm}} & \multicolumn{2}{c}{\textbf{ComputeFHE (Ours)}} \\
\cmidrule(lr){4-5}
 & & \textbf{Gates} & \textbf{Ct-Ct} & \textbf{Ct-Pt (Max.)} \\
\midrule
$5\times5$ Matrix Mult. & 16 & 95.9K & \textbf{46.4K} & \textbf{18.1K} \\
$10\times10$ Matrix Mult. & 16 & 774K & \textbf{374K} & \textbf{147.9K} \\
Squared Euclid. Dist. ($n = 32$) & 32 & 106.2K & \textbf{50.1K} & \textbf{49.1K} \\
Squared Euclid. Dist. ($n = 64$) & 32 & 207.4K & \textbf{100.3K} & \textbf{98.2K} \\
\bottomrule
\end{tabular}
\end{table}

To further evaluate the scalability of our optimizations on composite, end-to-end workloads, Table \ref{tab:helm_comparison} compares the total gate counts required by ComputeFHE against the gate-level evaluation baseline of HELM \cite{gouert2025helm}. The evaluation encompasses two representative privacy-preserving primitives: 16-bit matrix multiplication ($5\times5$ and $10\times10$) and 32-bit squared Euclidean distance ($n = 32$ and $n = 64$).

Across all evaluated benchmarks, the Ciphertext-Ciphertext (Ct-Ct) implementation of ComputeFHE consistently reduces the required gate count by more than $2\times$ (over $51\%$ reduction) compared to HELM's gate-level synthesis. Specifically, for $10\times10$ matrix multiplication, the gate count decreases from $774\text{K}$ to $374\text{K}$ ($2.07\times$ reduction), while for the 64-dimensional squared Euclidean distance, it drops from $207.4\text{K}$ to $100.3\text{K}$ ($2.07\times$ reduction).

When one operand is available in plaintext---a common scenario in privacy-preserving machine learning inference and encrypted database queries---the Ciphertext-Plaintext (Ct-Pt) optimizations yield even more pronounced improvements. Crucially, the Ct-Pt figures reported in Table \ref{tab:helm_comparison} represent strict worst-case upper bounds; depending on the specific values of the plaintext inputs (e.g., their Hamming weights), the actual bootstrapping count encountered at runtime will not exceed these values and is typically substantially lower on average. Even under these worst-case bounds, replacing encrypted-encrypted scalar products with optimized Ct-Pt multiplications in matrix multiplication drives the total gate count down to at most $18.1\text{K}$ for $5\times5$ matrices and $147.9\text{K}$ for $10\times10$ matrices, corresponding to $5.30\times$ and $5.23\times$ reductions (approximately $81\%$) over HELM, respectively. For the squared Euclidean distance benchmarks ($\sum_{i=1}^{n}(x_i - y_i)^2$), the incremental reduction from Ct-Ct to Ct-Pt is comparatively modest (from $50.1\text{K}$ to $49.1\text{K}$ for $n = 32$, and from $100.3\text{K}$ to $98.2\text{K}$ for $n = 64$). This behavior is structurally expected: although the element-wise subtractions benefit from Ct-Pt optimization when one vector is in plaintext, the subsequent squaring operations remain Ct-Ct multiplications and thus continue to dominate the overall circuit complexity. Nevertheless, ComputeFHE still maintains a $2.11\times$ to $2.16\times$ overall gate-count advantage over HELM across these distance metrics.

Beyond raw gate-count reductions, Ct-Pt evaluation highlights a fundamental practical limitation of automated circuit-synthesis approaches. To exploit plaintext operands through static logic optimization, synthesis-based frameworks must execute a separate, computationally expensive circuit-optimization pass for every distinct plaintext value. This requirement renders static synthesis impractical in real-world deployments where plaintext inputs change dynamically across queries or model updates. In contrast, our method dynamically accommodates arbitrary plaintext inputs at runtime without requiring offline re-synthesis, thereby delivering both superior bootstrapping efficiency and practical flexibility.

\subsection{Error Rate Evaluation}
In LWE-based cryptosystems, homomorphic evaluations fundamentally involve the addition and scaling of ciphertexts, which inherently leads to noise accumulation. If the accumulated noise exceeds the allocated noise budget, it interferes with the encoded message, ultimately resulting in decryption failures or corrupted bootstrapping operations. Therefore, accurately measuring the error rates of homomorphic operations is critical to demonstrate that the data processing remains strictly within acceptable and reliable bounds.

In the context of TFHE, the noise term is modeled as a zero-mean normally distributed random variable. Consequently, given the noise standard deviation of a bootstrapped ciphertext ($\sigma$), the ciphertext modulus ($q$), and the plaintext message modulus ($p$), the decryption error probability ($E$) of a ciphertext can be formulated as follows:
\[
    E = 1 - \text{erf}\left(\frac{q / (2p)}{\sqrt{2}\sigma}\right)
\]
This formulation represents the probability that the extracted message will be corrupted by noise during the rounding phase of decryption (i.e., the probability of the noise overflowing into the least significant bit of the message space). 

As successive homomorphic operations scale and accumulate ciphertexts, the standard deviation of the underlying noise grows, thereby increasing the probability of a decryption error. Table \ref{tab:noise_stdev} presents the modulus values ($q$) and the empirically measured noise standard deviations ($\sigma$) for bootstrapped ciphertexts in OpenFHE across different security levels, obtained over $10,000$ independent executions. Building upon these empirical measurements, the upper-bound error probabilities for the selected operations evaluated in this study were calculated using the methodology described in \cite{tasel2025improved}. These final error bounds are reported in a logarithmic scale ($\log_2(E)$) in Table \ref{tab:error_bounds}.

\begin{table}[h!]
\centering
\caption{Ciphertext modulus ($q$) and empirically measured noise standard deviation of bootstrapped ciphertexts over $10,000$ independent runs.}
\label{tab:noise_stdev}
\begin{tabular}{lcc}
\toprule
\textbf{Parameter Profile} & \textbf{Modulus ($q$)} & \textbf{Noise Std. Dev. ($\sigma$)} \\
\midrule
\texttt{STD128}   & 1024 & 16.01221409 \\
\texttt{STD128\_3} & 1024 & 7.03227559 \\
\texttt{STD192}   & 2048 & 34.54996382 \\
\texttt{STD192\_3} & 4096 & 32.86715686 \\
\texttt{STD256}   & 2048 & 24.07318010 \\
\texttt{STD256\_3} & 2048 & 12.54535771 \\
\bottomrule
\end{tabular}
\end{table}

Because the cryptosystem parameters utilized in the optimized approach inherently provide a larger noise budget, a substantial reduction in error probabilities is observed when compared to the standard implementation. These robust error margins clearly demonstrate that the proposed optimized operations are highly feasible for practical, real-world applications.

As the operational bit size increases, the number of sequential intermediate evaluations naturally grows. This accumulation inevitably reduces the joint probability of error-free evaluations across the circuit, consequently leading to an increased overall error rate. However, it is crucial to recognize that the reported error probabilities represent strict theoretical upper bounds. In practical software implementations, the pseudorandom number generators (PRNGs) responsible for sampling the normally distributed noise are mathematically bounded to a finite range, rather than strictly spanning from negative to positive infinity. Because the noise distribution is effectively truncated in practice, the actual empirical error rates encountered during execution are expected to be significantly lower than these conservative theoretical estimates.

\begin{table}[h!]
\centering
\caption{Upper-bound $\log_2(\text{error})$ probabilities for the selected operations across varying security levels. Lower (more negative) values indicate smaller error probabilities.}
\label{tab:error_bounds}
\begin{tabular}{l c rr rr rr}
\toprule
\multirow{2}{*}{\textbf{Op.}} & \multirow{2}{*}{\textbf{Bits}} & \multicolumn{2}{c}{\textbf{128-bit}} & \multicolumn{2}{c}{\textbf{192-bit}} & \multicolumn{2}{c}{\textbf{256-bit}} \\
\cmidrule(lr){3-4} \cmidrule(lr){5-6} \cmidrule(lr){7-8}
 & & \textbf{Std} & \textbf{Opt} & \textbf{Std} & \textbf{Opt} & \textbf{Std} & \textbf{Opt} \\
\midrule
MUX
 & 1 & -24 & \textbf{-43} & -21 & \textbf{-32} & -42 & \textbf{-53} \\
\midrule
DS
 & 1 & -25 & \textbf{-43} & -22 & \textbf{-32} & -43 & \textbf{-53} \\
\midrule
\multirow{4}{*}{\begin{tabular}{@{}l@{}}ADDNC \\ SUBNC\end{tabular}}
  & 4 & -24 & \textbf{-41} & -20 & \textbf{-31} & -42 & \textbf{-52} \\
  & 8 & -22 & \textbf{-40} & -19 & \textbf{-29} & -40 & \textbf{-51} \\
  & 16 & -21 & \textbf{-39} & -18 & \textbf{-28} & -39 & \textbf{-50} \\
  & 32 & -20 & \textbf{-38} & -17 & \textbf{-27} & -38 & \textbf{-49} \\
\midrule
\multirow{4}{*}{\begin{tabular}{@{}l@{}}CLTE \\ CGT\end{tabular}}
  & 4 & -24 & \textbf{-122} & -21 & \textbf{-90} & -42 & \textbf{-153} \\
  & 8 & -23 & \textbf{-121} & -20 & \textbf{-89} & -41 & \textbf{-152} \\
  & 16 & -22 & \textbf{-120} & -19 & \textbf{-87} & -40 & \textbf{-150} \\
  & 32 & -21 & \textbf{-119} & -18 & \textbf{-86} & -39 & \textbf{-149} \\
\midrule
\multirow{4}{*}{\begin{tabular}{@{}l@{}}CEQ \\ CNEQ\end{tabular}}
  & 4 & -24 & \textbf{-122} & -21 & \textbf{-90} & -42 & \textbf{-153} \\
  & 8 & -23 & \textbf{-121} & -20 & \textbf{-89} & -41 & \textbf{-152} \\
  & 16 & -22 & \textbf{-120} & -19 & \textbf{-87} & -40 & \textbf{-150} \\
  & 32 & -21 & \textbf{-119} & -18 & \textbf{-86} & -39 & \textbf{-149} \\
\midrule
\multirow{4}{*}{F.MUL}
  & 4 & -20 & \textbf{-42} & -17 & \textbf{-31} & -38 & \textbf{-52} \\
  & 8 & -18 & \textbf{-40} & -15 & \textbf{-30} & -36 & \textbf{-51} \\
  & 16 & -16 & \textbf{-39} & -12 & \textbf{-28} & -34 & \textbf{-50} \\
  & 32 & -14 & \textbf{-38} & -10 & \textbf{-27} & -32 & \textbf{-49} \\
\midrule
\multirow{4}{*}{\begin{tabular}{@{}l@{}}F.MUL \\ FAST\end{tabular}}
  & 4 & -21 & \textbf{-40} & -18 & \textbf{-30} & -39 & \textbf{-51} \\
  & 8 & -19 & \textbf{-39} & -15 & \textbf{-28} & -37 & \textbf{-50} \\
  & 16 & -17 & \textbf{-38} & -13 & \textbf{-27} & -35 & \textbf{-49} \\
  & 32 & -15 & \textbf{-37} & -11 & \textbf{-26} & -33 & \textbf{-48} \\
\midrule
\multirow{4}{*}{MUL}
  & 4 & -22 & \textbf{-81} & -19 & \textbf{-60} & -40 & \textbf{-102} \\
  & 8 & -19 & \textbf{-78} & -16 & \textbf{-57} & -37 & \textbf{-99} \\
  & 16 & -17 & \textbf{-76} & -14 & \textbf{-54} & -35 & \textbf{-96} \\
  & 32 & -15 & \textbf{-74} & -11 & \textbf{-52} & -33 & \textbf{-94} \\
\midrule
\multirow{4}{*}{\begin{tabular}{@{}l@{}}MUL \\ FAST\end{tabular}}
  & 4 & -23 & \textbf{-41} & -19 & \textbf{-31} & -41 & \textbf{-52} \\
  & 8 & -20 & \textbf{-40} & -17 & \textbf{-29} & -38 & \textbf{-51} \\
  & 16 & -18 & \textbf{-39} & -14 & \textbf{-28} & -36 & \textbf{-50} \\
  & 32 & -16 & \textbf{-38} & -12 & \textbf{-27} & -34 & \textbf{-49} \\
\midrule
\multirow{4}{*}{BOOTHS.}
  & 4 & -20 & \textbf{-79} & -16 & \textbf{-57} & -38 & \textbf{-99} \\
  & 8 & -18 & \textbf{-76} & -14 & \textbf{-55} & -36 & \textbf{-97} \\
  & 16 & -16 & \textbf{-74} & -12 & \textbf{-53} & -34 & \textbf{-95} \\
  & 32 & -14 & \textbf{-72} & -10 & \textbf{-51} & -32 & \textbf{-93} \\
\midrule
\multirow{4}{*}{NEG}
  & 4 & -24 & \textbf{-41} & -20 & \textbf{-31} & -42 & \textbf{-52} \\
  & 8 & -22 & \textbf{-40} & -19 & \textbf{-29} & -40 & \textbf{-51} \\
  & 16 & -21 & \textbf{-39} & -18 & \textbf{-28} & -39 & \textbf{-50} \\
  & 32 & -20 & \textbf{-38} & -17 & \textbf{-27} & -38 & \textbf{-49} \\
\bottomrule
\end{tabular}
\end{table}

\section{Conclusion}

In this study, we extended our previous gate-level optimization framework for Torus Fully Homomorphic Encryption (TFHE) \cite{tasel2025improved} by systematically addressing ciphertext-plaintext (Ct-Pt) arithmetic and expanding the inventory of optimized ciphertext-ciphertext (Ct-Ct) primitives. While our prior work established 3-input gate optimizations for pure Ct-Ct addition, subtraction, comparison, and multiplication, it left Ct-Pt operations, homomorphic division, negation optimization, and efficient conditional routing as key open challenges. The present work directly complements and completes that foundation---remaining strictly within the $p = 4$ plaintext space---by introducing the single-bootstrapping Digit-Sum (DS) gate for carry-free Ct-Pt addition, subtraction, and Ct-Ct negation, fast multiplication variants (FULLMUL\_FAST and MUL\_FAST), optimized homomorphic division across all operand combinations (i.e., Ct-Ct, Ct/Pt, and Pt/Ct), and reduced-cost multiplexer (MUX) and conditional swap (SwapIf) primitives.

Experimental evaluations conducted in OpenFHE across 128-, 192-, and 256-bit security levels confirm the effectiveness of the proposed constructions. At the gate level, our optimizations reduce bootstrapping counts by up to $2.45\times$ for Ct-Pt arithmetic and up to $2.40\times$ for the newly optimized Ct-Ct primitives. When accounting for the increased per-bootstrapping latency of the 3-input parameter profiles (\texttt{STD*\_3}), the proposed methods still achieve effective execution-time speedups exceeding $2.20\times$ on arithmetic-intensive operations. Benchmarking against state-of-the-art TFHE circuit-synthesis frameworks---including FHEDA \cite{singh2024fheda}, Singh et al. \cite{singh2025efficient}, BOLT \cite{chaturvedi2026bolt}, and FHEMIST \cite{singh2026fhemist}---demonstrates substantial gate-count reductions across all 64-bit arithmetic primitives, such as halving the bootstrapping requirement for addition, subtraction, and negation relative to FHEMIST. On composite workloads against HELM's gate-level baseline \cite{gouert2025helm}, our framework reduces gate counts by over $51\%$ in Ct-Ct evaluations and by up to $81\%$ ($5.30\times$) in worst-case Ct-Pt matrix multiplication, while dynamically accommodating arbitrary plaintext inputs at runtime without the offline per-input re-synthesis overhead inherent to static circuit compilers. Furthermore, empirical noise measurements and theoretical upper-bound error analyses demonstrate that the larger noise budgets of the \texttt{STD*\_3} profiles yield markedly lower decryption failure probabilities than standard 2-input configurations, affirming the practical reliability of the proposed operations.

Despite these gains, an objective assessment highlights important limitations and scope boundaries. First, because 3-input gates mandate \texttt{STD*\_3} parameter sets with higher single-bootstrapping latency, operations whose bootstrapping counts remain unchanged (Ct-Pt comparisons CEQ, CNEQ, CLTE, and CGT) or decrease only marginally (Ct/Pt DIV and SwapIf at 128- and 256-bit security) incur a runtime penalty relative to standard 2-input profiles, although hardware-accelerated backends such as Intel HEXL \cite{tacsel2026computefhe} help narrow this gap. Second, even with our optimizations, homomorphic division retains quadratic bootstrapping complexity ($O(l^2)$) and remains considerably more expensive than addition and multiplication; consequently, TFHE algorithms should still minimize or reformulate division and modulo operations wherever possible. More broadly, our gate-level fixed-point approach is particularly well suited for exact integer or low-to-moderate precision (4--32-bit) workloads involving frequent nonlinear comparisons, branching, oblivious data movement, or dynamically changing plaintext operands. Conversely, it is less suitable for real-time high-precision arithmetic (e.g., 64- or 128-bit dense multiplications and divisions) or massively batched, high-throughput approximate linear algebra, where SIMD-oriented RLWE schemes such as CKKS, BFV, or BGV remain more advantageous.

Building on the unified Ct-Ct and Ct-Pt arithmetic library established by this study and our prior works \cite{tasel2025improved, tacsel2026computefhe}, several promising research directions remain open. At the algorithmic level, adapting sub-quadratic multiplication techniques (such as Karatsuba multiplication), exploring alternative division strategies (e.g., modular multiplicative inverses and signed division refinements), and designing FHE-friendly floating-point representations warrant further investigation. At the execution level, combining our reduced-bootstrapping circuits with circuit-level parallelism---such as parallel-prefix adders and tree-based partial-product reduction---as well as multi-threaded CPU and GPU acceleration can further lower end-to-end latency. Finally, on the application side, our optimized Ct-Pt and conditional primitives provide a strong foundation for constructing practical privacy-preserving machine learning (PPML) models---such as quantized neural network inference with plaintext weights, decision trees, and distance-based classifiers---as well as privacy-preserving image processing and enhancement pipelines (e.g., spatial filtering, contrast stretching, thresholding, and histogram-based operations), ultimately advancing toward broader privacy-preserving general-purpose computation where both data and control flow remain concealed.

\backmatter




\section*{Declarations}

\bmhead{Author contributions}
Faris Serdar Taşel and Ayşe Nurdan Saran contributed equally to this work, including writing and reviewing the manuscript, as well as preparing the figures and tables.
\bmhead{Funding}
No funding was received for conducting this study.
\bmhead{Data Availability}
No datasets were generated or analyzed during the current study.
\bmhead{Competing interests}
The authors declare no competing interests.
\bmhead{Ethical approval}
No ethical approval is required for the study.

\bibliography{tfhebib}

\end{document}